\documentclass[11pt]{article}
\usepackage[a4paper,margin=2.3cm]{geometry}
\usepackage[utf8]{inputenc}
\usepackage[T1]{fontenc}
\usepackage{lmodern}
\usepackage{amsmath,amssymb,graphicx,booktabs,xcolor,longtable,array}
\usepackage[round,sort]{natbib}
\usepackage{pdflscape}
\usepackage[hidelinks]{hyperref}
\usepackage{caption}
\newcommand{\Msun}{M_\odot}
\newcommand{\msun}{\,$M_\odot$}
\newcommand{\uas}{\,$\mu$as}

\title{\bfseries Weighing neutron stars and white dwarfs in wide accreting binaries}
\author{Sayantan Bhattacharya and Sudip Bhattacharyya\\[4pt]
{\small Department of Astronomy and Astrophysics, Tata Institute of Fundamental Research,}\\
{\small Homi Bhabha Road, Colaba, Mumbai 400005, India}}
\date{}

\begin{document}
\maketitle

\begin{abstract}
Neutron-star masses probe cold matter at several times nuclear density and the supernovae that form them, and white-dwarf masses decide whether accreting white dwarfs explode as type~Ia supernovae. Precise masses come mostly from short-period binaries with measurable inclinations, yet many accreting neutron stars and white dwarfs orbit Be stars or red giants with periods of months to years. There only the companion star's velocity or the pulsar's orbit is measurable, so compact-object masses have been assumed or modelled. Here we use Gaia epoch astrometry to trace the companion star's orbit on the sky in fourteen such binaries, giving the first astrometric masses for their compact objects. The masses, validated on interferometric and eclipsing binaries, show that the best-measured accreting neutron stars remain near their birth masses (1.3--1.4\msun). The companions of at least three $\gamma$~Cassiopeiae stars are lighter than any precisely weighed neutron star. The white-dwarf mass of the overdue recurrent nova T~Coronae Borealis (1.23\msun) lies below near-Chandrasekhar model predictions. This first demonstration establishes astrometry as a way to weigh compact objects in wide accreting binaries, which future Gaia data will extend to population level.
\end{abstract}

\section{Introduction}

The masses of white dwarfs and neutron stars are among the most informative numbers in astrophysics. A neutron star's mass at birth records the core collapse that formed it \citep{podsiadlowski2004,schwab2010,ozel2012}. Neutron-star masses, from the lightest to the heaviest, bound the equation of state of dense matter \citep{demorest2010,fonseca2021,drischler2021}. The mass of an accreting white dwarf decides whether it can approach the Chandrasekhar limit and explode as a type Ia supernova \citep{hillman2016}. Yet almost all precise masses come from radio pulsars in relativistic orbits, eclipsing or double-lined binaries and short-period X-ray binaries \citep{ozel2016,bhattacharyya2010}. Many of these neutron stars have been spun up by accretion, so their present masses need not be their birth masses \citep{ozel2012}.

Many compact objects instead live in wide binaries, with orbital periods of months to years, and accrete from the wind or circumstellar disc of a luminous companion. Be/X-ray binaries, in which an X-ray pulsar orbits a rapidly rotating B-type star, are the most numerous high-mass X-ray binaries in the Galaxy \citep{reig2011}. Symbiotic X-ray binaries pair neutron stars with red giants \citep{yungelson2019}. The $\gamma$~Cassiopeiae ($\gamma$~Cas) stars are Be stars with unusually hard thermal X-rays, whose origin (accretion onto a white dwarf or a neutron star, or magnetic interaction between the star and its disc) has been debated for decades \citep{smith2016,postnov2017,naze2022}. Symbiotic binaries with white dwarfs include the recurrent novae. In all of these systems only one star is measured, so the orbit gives a mass function but not the inclination. Masses have therefore been assumed, often at 1.4\msun, or inferred from accretion-torque theory for X-ray pulsars \citep{ghosh1979,yatabe2018} and from binary and outburst models for recurrent novae \citep{hinkle2025}.

Astrometry supplies the missing inclination. The luminous star moves on a small ellipse whose shape and orientation on the sky fix the inclination, and whose angular size, with the parallax, fixes the physical size of the orbit. For a Be star one kiloparsec away, orbiting a neutron star every few hundred days, the ellipse spans a few hundred microarcseconds. This is within the reach of the 66-month epoch astrometry of the fourth Gaia data release (DR4) \citep{gaiadr4,gaiadr4astrom}, which has already revealed dormant black holes and neutron-star candidates in non-interacting binaries \citep{gaiadr4bh,elbadry2024ns} and weighed rotation-powered pulsars with Be-star companions \citep{moldon2026,shen2026}.

Here we report reflex orbits (astrometric or photocentre orbits), measured from Gaia DR4 epoch astrometry, of the luminous star in fourteen wide accreting binaries: five neutron-star X-ray binaries, six $\gamma$~Cas systems and three symbiotic binaries with white dwarfs (Figure~1, Table~1). We fit the individual CCD measurements, with the orbital period, and where available the phase, fixed by independent spectroscopic, X-ray timing or eclipse ephemerides, and we validate the analysis on five Be stars whose stripped-star companions have interferometric orbits (Section~\ref{sec:methods}). Astrometric orbits of X-ray binaries were proposed before Gaia \citep{tomsick2010,yamaguchi2018}, and the DR4 catalogue contains pipeline orbits for four of our systems \citep{gaiadr4}. To our knowledge these are the first astrometric orbits of Be/X-ray binaries, the first geometric inclination of T~CrB, and the first masses from astrometric orbits for neutron stars in Be/X-ray and symbiotic X-ray binaries, for the companions of $\gamma$~Cas stars and for the white dwarfs of recurrent novae. Because each mass also uses a model mass for the luminous star, the masses are semi-dynamical.

\begin{figure}[!tbp]
\centering
\includegraphics[width=\textwidth]{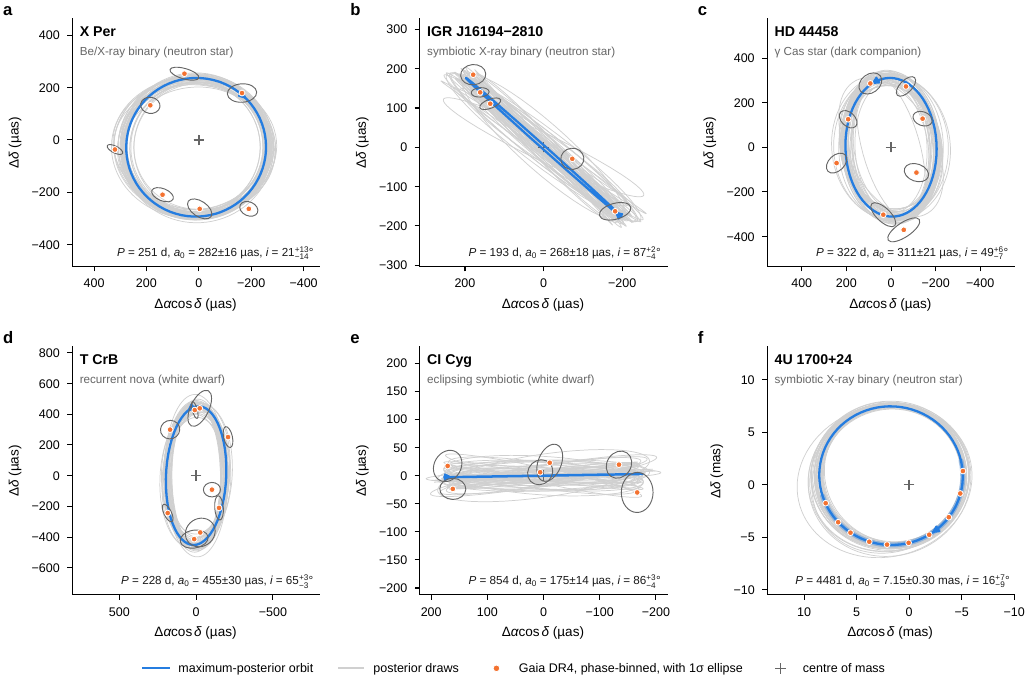}
\caption{\textbf{Reflex orbits of the luminous star in six wide accreting binaries, measured with Gaia DR4 epoch astrometry.}
\textbf{a},~X~Per (Be/X-ray binary, neutron star). \textbf{b},~IGR~J16194$-$2810 (symbiotic X-ray binary, neutron star). \textbf{c},~HD~44458 ($\gamma$~Cas star). \textbf{d},~T~CrB (recurrent nova, white dwarf). \textbf{e},~CI~Cyg (eclipsing symbiotic binary, white dwarf). \textbf{f},~4U~1700+24 (symbiotic X-ray binary, neutron star; note the milliarcsecond scale).
Blue curves show the maximum-posterior orbit on the sky and grey curves 40 draws from the posterior; arrows give the direction of motion. Orange points are the Gaia along-scan measurements, after removal of position, proper motion and parallax, averaged in bins of orbital phase and shown as offsets from the model at each bin's mean phase, with 1$\sigma$ ellipses. In \textbf{d}, one bin with too narrow a range of scan angles to fix both coordinates is not shown; it is used in the fit. In \textbf{f}, Gaia covers about 45\% of the 12-year orbit, and the period and eccentricity come from the joint fit with radial velocities. Each panel gives the period $P$, the photocentre semi-major axis $a_0$ and the inclination $i$ (folded to 0--90$^\circ$), with 68\% intervals. For the two nearly face-on orbits the inclination interval is widened to match the scatter of refits to simulated data (Section~\ref{sec:methods}). East is to the left.}
\end{figure}

\section{Results}
\subsection{Reflex orbits at the known periods}
At the orbital period known from other data, adding a reflex orbit to the single-star astrometric model improves the likelihood of every system by $2\Delta\ln L = 37$--650. Each value exceeds every value obtained at random trial periods in the same data (Table~2, Figure~5) and in 104 single stars of matched brightness and colour at the same periods, a false-alarm probability below $1.2\times10^{-3}$ for every system (Section~\ref{sec:methods}). In the two Be/X-ray binaries with long X-ray timing records, X~Per and GX~304-1, a blind period search of the Gaia data alone finds the orbital period as its strongest peak, and the peak disappears once the timing orbit is subtracted (Figure~5). Fitted with period, eccentricity and time of periastron all free, the Gaia data of X~Per give a period of $252.9^{+1.4}_{-1.3}$\,d and a periastron time within $3\pm20$\,d of the X-ray timing ephemeris (Figure~6, Section~\ref{sec:methods}). The photocentre orbits range from 0.07 to 7\,mas in semi-major axis (Table~1, Table~3). Their phases agree with the independent ephemerides in all nine systems where these can be compared (Figure~2b).

\begin{table*}[!tbp]
\centering
\caption{Gaia DR4 masses of compact objects in wide accreting binaries.}\label{tab:main}
\scriptsize
\setlength{\tabcolsep}{3pt}
\begin{tabular}{lllllll}
\toprule
System & Compact object & $P$ (d) & $i$ ($^\circ$) & $d$ (kpc) & $M_{\rm lum}$ ($M_\odot$) & $M_{\rm c}$ ($M_\odot$) \\
\midrule
\multicolumn{7}{l}{\textit{Be/X-ray binaries (neutron stars)}} \\
X Per & NS (pulsar) & $251.0$ & $21^{+13}_{-14}$$^{d}$ & $0.620\pm0.010$ & $14.8\pm1.5$ & $1.43^{+0.15}_{-0.14}$ \\
GX 304-1 & NS (pulsar) & $132.19$ & $34$--$59^{a}$ & $1.75$ & $12\pm3$ & $1.2\pm0.3$ \\
\addlinespace
\multicolumn{7}{l}{\textit{Symbiotic X-ray binaries (neutron stars)}} \\
IGR J16194$-$2810 & NS (pulsar) & $192.73$ & $87^{+2}_{-4}$ & $1.95\pm0.08$ & $1.0\pm0.2$ & $1.28\pm0.12$ \\
4U 1954+319 & NS (pulsar) & $1522^{+47}_{-37}$ & $67^{+4}_{-4}$ & $2.82\pm0.15$ & $9^{+6}_{-2}$ & $1.33^{+0.33}_{-0.24}$ \\
4U 1700+24 & NS (probable) & $4495^{+61}_{-55}$ & $16^{+7}_{-9}$$^{d}$ & $0.56\pm0.01$ & $1.6^{+0.1}_{-0.2}$ & $1.64^{+0.14}_{-0.12}$$^{b}$ \\
\addlinespace
\multicolumn{7}{l}{\textit{$\gamma$~Cas stars}} \\
BZ Cru & dark companion & $215.1\pm3$ & $57^{+7}_{-9}$ & $0.43\pm0.01$ & 15 & $1.32^{+0.27}_{-0.24}$ \\
HD 44458 & dark companion & $322.1\pm1.7$ & $49^{+6}_{-7}$ & $0.52\pm0.01$ & 10 & $0.89^{+0.17}_{-0.15}$ \\
HD 45995 & dark companion & $103.1\pm1$ & $42^{+14}_{-16}$ & $0.58\pm0.01$ & 7.3 & $0.86^{+0.20}_{-0.15}$ \\
V558 Lyr & dark companion & $86.88\pm0.24$ & $50^{+11}_{-15}$ & $0.59\pm0.01$ & 5.4 & $0.66^{+0.14}_{-0.12}$ \\
V750 Ara & dark companion & $95.23\pm0.07$ & $48^{+13}_{-17}$ & $1.04\pm0.03$ & 11 & $1.30^{+0.36}_{-0.25}$ \\
\addlinespace
\multicolumn{7}{l}{\textit{Symbiotic binaries with white dwarfs}} \\
T CrB & WD (recurrent nova) & $227.5494\pm0.0049$ & $65\pm3$ & $0.91\pm0.03$ & $0.82^{+0.15}_{-0.13}$ & $1.23\pm0.10^{c}$ \\
RS Oph & WD (recurrent nova) & $453.6\pm0.4$ & $75^{+7}_{-8}$ & $1.96\pm0.09$ & 0.8 & $0.97^{+0.16}_{-0.13}$ \\
CI Cyg & WD & $854\pm2$ & $86^{+2}_{-4}$ & $2.17\pm0.09$ & 1.5 & $0.51^{+0.09}_{-0.07}$ \\
\bottomrule
\end{tabular}
\par\raggedright\footnotesize Notes. Medians and 68\% intervals; $i$ from the Gaia DR4 reflex orbit, folded to 0--90$^\circ$; $d$ from the parallax of the orbit fit. $M_{\rm lum}$: mass of the luminous star assumed (for the $\gamma$~Cas stars, a spectral-type value with $\pm25\%$ lognormal scatter; for T CrB, the value implied by its interferometric radius). $M_{\rm c}$: compact-object mass; details, the alternative mass routes and the controls are in Table~3. V810 Cas is omitted (its astrometric and spectroscopic orbits disagree; Section~\ref{sec:methods}). $^{a}$Range over four timing orbits. $^{b}$For a 1.6\,$M_\odot$ giant (1.34 for 1.0\,$M_\odot$). $^{c}$With the interferometric radius and ellipsoidal amplitude of the giant. $^{d}$Widened by 1.55 (X Per) and 1.44 (4U 1700+24) to match the scatter of refits to simulated data (Section~\ref{sec:methods}). Dark companion: no companion light detected (Section~\ref{sec:methods}); the mass alone does not distinguish a white dwarf from a stripped helium star.
\end{table*}

\subsection{Checks against independent orbits}
Can a reflex orbit of a few hundred microarcseconds be trusted for bright, variable emission-line stars? We tested the analysis in four ways. First, we applied the identical pipeline to five Be stars with hot subdwarf (sdO) companions whose visual orbits have been measured with optical interferometry \citep{klement2024}. Gaia's inclinations agree with the interferometric values to within $1.2\sigma$, with the same sense of rotation on the sky in every case (Figure~2a). The nodes agree within $2\sigma$, and companion masses derived as for the $\gamma$~Cas stars match the dynamical masses (Figure~9). Second, in the eclipsing symbiotic binary CI~Cyg, Gaia gives an inclination of $86^{+2}_{-4}$ degrees, as eclipses require, and a conjunction $17\pm11$\,d before the adopted eclipse epoch (Figure~11). Third, the size of the photocentre orbit can be predicted from the spectroscopic orbit with Gaia's own inclination and parallax, without assuming any stellar mass. For systems whose companions are dark at optical wavelengths the ratio of measured to predicted size is $1.06\pm0.06$ (Figure~2c). Systems whose companions add light (hot subdwarfs, and white dwarfs inside ionized nebulae) fall below unity, as dilution of the photocentre predicts; dilution shrinks the orbit without changing its shape or inclination (Section~\ref{sec:methods}). Fourth, refits of simulated data recover orbit sizes and masses without significant bias and with the quoted uncertainties, except for the inclinations of the two nearly face-on orbits, which we widen accordingly (Section~\ref{sec:methods}).

\begin{figure}[!tbp]
\centering
\includegraphics[width=\textwidth]{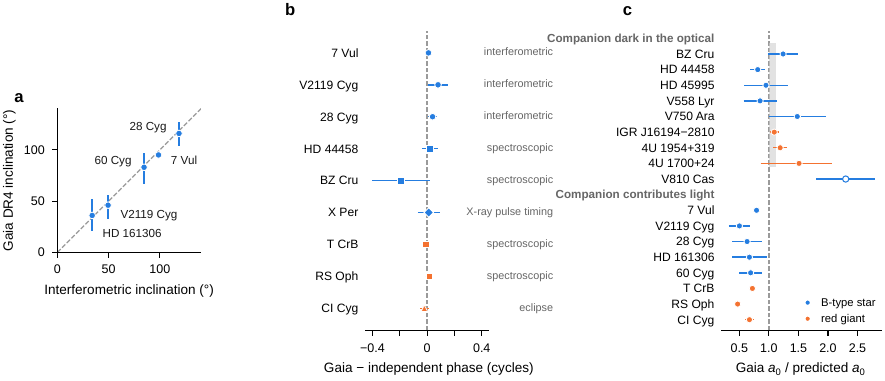}
\caption{\textbf{Gaia DR4 orbits agree with independent orbits.}
\textbf{a},~Gaia inclination against the inclination of the interferometric visual orbit for five Be+sdO binaries \citep{klement2024}. The dashed line marks equality. Values above 90$^\circ$ denote clockwise motion on the sky; the sense of rotation agrees in every case.
\textbf{b},~Difference between the Gaia time of conjunction and that of an independent ephemeris (interferometric orbit, radial-velocity orbit, X-ray pulse timing or eclipse, as labelled), in orbital cycles. Thin bars combine the Gaia and ephemeris uncertainties; thick bars, where shown, are Gaia alone.
\textbf{c},~Size of the Gaia photocentre orbit divided by the size predicted from the radial-velocity semi-amplitude, the period, Gaia's inclination and Gaia's parallax; no stellar masses are assumed. Systems with companions that are dark at optical wavelengths cluster around unity; the grey band is their weighted mean, $1.06\pm0.06$, excluding V810~Cas (open symbol; Section~\ref{sec:methods}). Systems whose companions add light (hot subdwarfs, and accreting white dwarfs with nebular emission) fall below unity, as expected for a diluted photocentre.
Error bars are 68\% intervals.}
\end{figure}

\subsection{Neutron stars near their birth mass}
X~Per is the nearest Be/X-ray binary, a slowly rotating X-ray pulsar in a 251-day orbit around a B0 star \citep{yatabe2018}. At its Gaia distance of $620\pm10$\,pc, evolutionary tracks give the Be star $14.8\pm1.5$\msun{} (Section~\ref{sec:methods}). The size of the photocentre orbit and the parallax give the astrometric mass function, $M_{\rm NS}^3/(M_{\rm NS}+M_*)^2$, without any inclination. With the Be-star mass this yields $M_{\rm NS}=1.43^{+0.15}_{-0.14}$\msun{} (Figure~3). The result is stable against the treatment of instrumental terms for this bright star (1.35--1.50\msun). Its uncertainty is dominated by that of the Be-star mass, on which it depends approximately as $M_{\rm NS}\propto M_*^{2/3}$ (Figure~6). The orbit is seen $21^{+13}_{-14}$ degrees from face-on, in agreement with the $30\pm1$ degrees implied by the X-ray timing orbit. Accretion-torque theory applied to the spin evolution of X~Per gave a neutron-star mass of $2.03\pm0.17$\msun, for an assumed distance of 0.81\,kpc \citep{yatabe2018}. Our mass is lower by $0.60\pm0.23$\msun{} ($2.6\sigma$; Figure~4a). A 2.03\msun{} neutron star would require a Be star of about 25\msun{}, much heavier than its spectral type and the Gaia distance allow (Figure~6b). At the Gaia distance the X-ray luminosity is also 40\% lower than assumed in the torque model.

\begin{figure}[!tbp]
\centering
\includegraphics[width=0.75\textwidth]{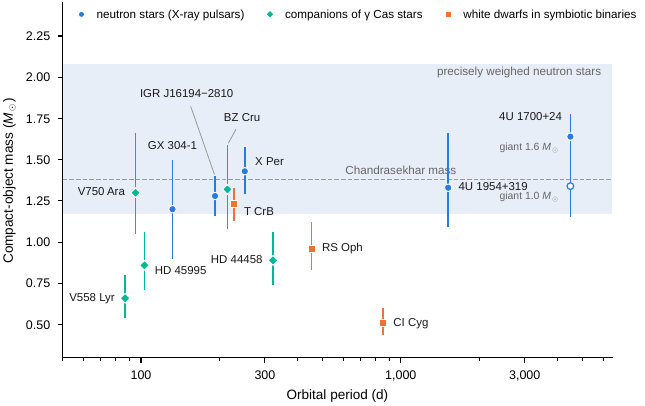}
\caption{\textbf{Compact-object masses from Gaia DR4 reflex orbits.}
Mass against orbital period for neutron stars in X-ray binaries (blue circles), the companions of $\gamma$~Cas stars (green diamonds) and white dwarfs in symbiotic binaries (orange squares). For 4U~1700+24 the filled symbol assumes a 1.6\msun{} red giant, as indicated by evolutionary tracks, and the open symbol a 1.0\msun{} giant. The shaded band spans the masses of precisely weighed neutron stars, from the lightest \citep{martinez2015} to the heaviest \citep{fonseca2021}; the dashed line marks the Chandrasekhar mass. Error bars are 68\% intervals and include the uncertainty in the mass of the luminous star (Table~2).}
\end{figure}

\begin{figure}[!tbp]
\centering
\includegraphics[width=\textwidth]{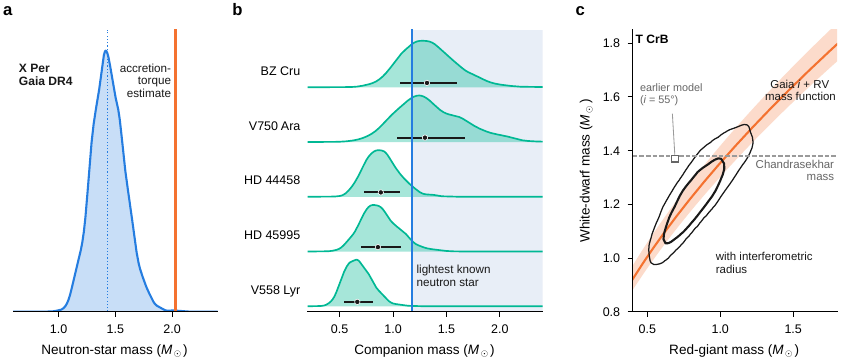}
\caption{\textbf{What the new masses test.}
\textbf{a},~Posterior distribution of the neutron-star mass in X~Per (dotted line: median). The orange line is the mass inferred from accretion-torque theory for an assumed distance of 0.81\,kpc \citep{yatabe2018}, $2.03\pm0.17$\msun{}; it lies at the 99.96th percentile of the posterior and, including its own uncertainty, $2.6\sigma$ from the Gaia mass.
\textbf{b},~Masses of the companions of five $\gamma$~Cas stars, from Gaia astrometry combined with radial velocities (points and bars: medians and 68\% intervals). The blue line and shading mark masses above that of the lightest precisely weighed neutron star \citep{martinez2015}. Three companions lie below it with probabilities of at least 94\%.
\textbf{c},~T~CrB. The orange band (68\%) shows the white-dwarf mass allowed by the Gaia inclination and the radial-velocity mass function \citep{hinkle2025}, as a function of the red-giant mass. The contours (68\% and 95\%) add the interferometric radius of the giant \citep{norris2026} and its ellipsoidal variability. The open square is an earlier model \citep{hinkle2025}, which has an inclination of 55$^\circ$. The dashed line marks the Chandrasekhar mass.}
\end{figure}

In GX~304-1, Gaia measures an orbit inclined by 34--59 degrees. Here the pulse-timing orbit itself depends on how the spin-up torque during outbursts is modelled (Figure~7). Across the timing solutions the neutron-star mass is $1.2\pm0.3$\msun, and its 95\% upper limit lies between 1.5 and 2.0\msun.

The symbiotic X-ray binaries extend the method to red-giant and supergiant donors. IGR~J16194$-$2810 contains a red giant of about 1\msun{} in a 193-day orbit \citep{nagarajan2024}. Gaia sees the orbit nearly edge-on ($87^{+2}_{-4}$ degrees), confirming geometrically the high inclination inferred from ellipsoidal variability, and its size matches the spectroscopic prediction ($1.09\pm0.08$). The giant should therefore eclipse the neutron star, as predicted from the light curve \citep{nagarajan2024}, for about 17 days per orbit; the only one of eleven archival X-ray pointings without a detection probably falls inside it (probability 64\%, against 9\% for a randomly timed observation; Figure~11d,e; Section~\ref{sec:methods}). With the spectroscopic mass function and a 1\msun{} giant this gives $M_{\rm NS}=1.28\pm0.12$\msun, consistent with the $1.23^{+0.05}_{-0.03}$\msun{} of the light-curve model \citep{nagarajan2024}; at this inclination the uncertainty is set by the giant's mass. In 4U~1954+319, a neutron star with a five-hour spin period orbiting an M supergiant \citep{hinkle2020}, Gaia and the radial velocities together close the orbit ($P=1{,}522^{+47}_{-37}$\,d, consistent with the DR4 catalogue \citep{gaiadr4}) and give $M_{\rm NS}=1.33^{+0.33}_{-0.24}$\msun{} for a supergiant of $9^{+6}_{-2}$\msun, a value that follows the uncertain supergiant mass; the radial-velocity route gives $1.11^{+0.24}_{-0.20}$\msun, and the difference may reflect a colour-dependent parallax offset for red stars (Appendix~\ref{note:4}). In 4U~1700+24 the Gaia data cover about 45\% of a 12-year orbit \citep{hinkle2019}. Fitted jointly with 29 years of radial velocities, the giant's reflex orbit has a semi-major axis of $7.15\pm0.30$\,mas and is seen $16^{+7}_{-9}$ degrees from face-on (Figure~1f, Figure~12). Without further fitting, this orbit predicts the 4.3\,mas\,yr$^{-1}$ Hipparcos--Gaia proper-motion anomaly ($\chi^2=0.2$; Figure~12f; Section~\ref{sec:methods}). The companion mass is $1.64^{+0.14}_{-0.12}$\msun{} for the 1.6\msun{} giant indicated by evolutionary tracks \citep{hinkle2019}, and 1.34--1.52\msun{} for giants of 1.0--1.3\msun. This favours a neutron star in a system where X-ray pulsations have never been detected \citep{hinkle2019}; a massive white dwarf is allowed only if the giant is lighter than about 1.1\msun.

These wind- and disc-fed neutron stars have accretion luminosities $L=GM\dot M/R$ of $10^{34}$--$10^{36}$\,erg\,s$^{-1}$, so $\dot M\approx10^{-12}$--$10^{-10}\,\Msun$\,yr$^{-1}$ and even ten million years of accretion adds at most about $10^{-3}\,\Msun$. Their masses are therefore their birth masses to within our uncertainties. This sets them apart from millisecond pulsars, which may have gained several tenths of a solar mass while being spun up \citep{ozel2016}. The two best-measured masses, in X~Per and IGR~J16194$-$2810, lie near the 1.3--1.4\msun{} peak inferred for young and slowly rotating pulsars \citep{ozel2012,schwab2010}, and the others are consistent with it. None approaches the 2\msun{} of the heaviest pulsars \citep{fonseca2021}.

The orbits also carry the imprint of the supernovae that formed these neutron stars. X~Per's orbit is nearly circular ($e=0.11$) despite its 251-day period. Such low-eccentricity Be/X-ray binaries have been attributed to neutron stars born with small kicks, possibly in electron-capture supernovae \citep{podsiadlowski2004}. These are expected to leave neutron stars near 1.25\msun{} \citep{schwab2010}. X~Per's mass is consistent with that value at $1.3\sigma$ but does not require it. The symbiotic X-ray binaries, with orbits of 0.5--12 years, resemble the wide neutron-star binaries with masses near 1.3\msun{} that Gaia has found among non-interacting stars \citep{elbadry2024ns}, observed after their companions have become giants. Their slowly spinning neutron stars may instead have formed by accretion-induced collapse of white dwarfs, which also yields about 1.25\msun{} \citep{schwab2010}, so the masses alone do not distinguish these channels.

\subsection{Compact companions of $\gamma$~Cas stars}
Radial-velocity monitoring has shown that several $\gamma$~Cas stars are single-lined binaries with periods of months \citep{naze2022,naze2026}. Gaia detects the reflex orbit of six of them at the spectroscopic periods of 76--322\,d (Figure~8). The others are excluded for reasons listed in Appendix~\ref{note:1}; apart from V810~Cas (below), none has radial velocities that indicate a heavy companion. Combining the astrometric orbit with the radial-velocity amplitude and a Be-star mass appropriate to the spectral type gives companion masses of 0.66--1.32\msun{} (Figure~4b, Table~1). Three companions (in HD~44458, HD~45995 and V558~Lyr) are lighter than the lightest neutron star with a precise dynamical mass \citep{martinez2015}, 1.17\msun, with probabilities of 94\% or more if the companions are dark (a stripped helium star would add light and raise the masses by 7--15\%; Section~\ref{sec:methods}). The other two (BZ~Cru and V750~Ara) lie near 1.3\msun{} and could be either. In the sixth star, V810~Cas, the Gaia orbit is 2.3 times larger than the radial velocities predict. No companion mass reconciles the two, so we do not report a mass for it (Section~\ref{sec:methods}).

The companions of at least three $\gamma$~Cas stars are therefore unlikely to be neutron stars. They also lie below the minimum mass expected for a neutron star formed by iron-core collapse \citep{suwa2018,muller2025}. Only two eclipsing X-ray pulsars have reported masses as low, 0.87--1.04\msun, and those values depend on the modelled Roche geometry \citep{rawls2011}. For these stars, Gaia disfavours models in which the hard X-rays come from a neutron star in the propeller regime \citep{postnov2017}. Radial-velocity mass functions and X-ray properties had already pointed to white-dwarf companions \citep{naze2022,gies2023}; Gaia's inclinations now turn them into masses. The masses are typical both of white dwarfs and of the stripped helium stars that orbit many Be stars \citep{klement2024}, which the Gaia data do not distinguish (Section~\ref{sec:methods}). If the companions are white dwarfs, accretion onto them is a natural source of the hard X-rays \citep{gies2023}. Gas falling onto a white dwarf is shock-heated to $kT\approx\frac{3}{16}\mu m_{\rm H}GM/R$. For the masses found here and the corresponding white-dwarf radii this is about 10--80\,keV (Section~\ref{sec:methods}), spanning the hot thermal plasma of ten or more kiloelectronvolts that defines the $\gamma$~Cas class \citep{smith2016}. Because this temperature rises steeply with mass, comparing each star's plasma temperature with its companion mass directly tests white-dwarf accretion. Gaia does not test models of magnetic interaction between the Be star and its disc \citep{smith2016}.

\subsection{Recurrent-nova white dwarfs}
T~Coronae Borealis (T~CrB), a red giant with a white-dwarf companion, erupted as a nova in 1866 and 1946, and its next eruption is overdue \citep{schaefer2023}. Published estimates of its inclination span 38--67 degrees and of its white-dwarf mass 1.2--1.4\msun, each resting on a model of the light curve, the emission lines or the eruption cycle \citep{shahbaz1997,belczynski1998,stanishev2004,maslennikova2023,hinkle2025,munari2025,baptista2026}. Gaia gives the first geometric inclination, $65\pm3$ degrees (Figure~1d). It agrees with the 55--63 degrees of ellipsoidal and radiative modelling \citep{belczynski1998,maslennikova2023,munari2025}, excludes the 38--46 degrees of early infrared modelling \citep{shahbaz1997} and disfavours, at $2.8\sigma$, the 55 degrees of a recent radial-velocity analysis \citep{hinkle2025} (Section~\ref{sec:methods}). With the radial-velocity mass function \citep{hinkle2025}, the Gaia inclination ties the white-dwarf mass to the giant's mass (Figure~4c). The ellipsoidal variability in the Gaia photometry requires the giant to fill its Roche lobe, as found also from spectroscopy and interferometry \citep{munari2025,norris2026}, and its interferometric radius \citep{norris2026} then fixes the giant mass at $0.82^{+0.15}_{-0.13}$\msun. The white-dwarf mass is $1.23\pm0.10$\msun{} (Figure~10); other radius constraints give 1.11--1.19\msun, and no radius constraint 1.38\msun. This agrees with the 1.2\msun{} inferred from ellipsoidal variability \citep{belczynski1998} and from the nova ignition condition \citep{baptista2026}. The 1.35--1.37\msun{} of models at 55--61 degrees \citep{hinkle2025,munari2025}, and the near-Chandrasekhar mass required by models of the 1946 light curve \citep{hachisu1999}, are less likely: the white dwarf exceeds 1.35\msun{} with a probability of 13\%.

The difference matters for the eruption. A nova ignites when the accreted envelope reaches a critical pressure at its base, $P\approx GM\Delta M_{\rm ign}/4\pi R^4$, so $\Delta M_{\rm ign}\propto R^4/M$ (Section~\ref{sec:methods}). Because white dwarfs shrink rapidly near the Chandrasekhar mass, a 1.23\msun{} white dwarf is expected to accumulate several times more matter before igniting than one of 1.37\msun{} and, for the observed 80-year recurrence, accrete correspondingly faster. The coming eruption will test this, because its decline rate and the duration of its supersoft X-ray phase both depend steeply on the white-dwarf mass \citep{hachisu1999,shara2018}. To reach the Chandrasekhar mass the white dwarf must gain another 0.15\msun, which requires eruptions to eject less mass than accumulates between them, the central uncertainty in single-degenerate models of type Ia supernovae \citep{hillman2016}; a white dwarf of oxygen and neon would instead collapse to a neutron star.

In RS~Ophiuchi (RS~Oph), the other well-studied Galactic recurrent nova, Gaia measures an inclination of $75^{+7}_{-8}$ degrees, consistent with the DR4 catalogue orbit \citep{gaiadr4}, and a distance of $1.96\pm0.09$\,kpc. For a giant of 0.8\msun, whose mass is not independently known, the white dwarf has $0.97^{+0.16}_{-0.13}$\msun, lighter than the 1.2--1.4\msun{} inferred from its spectra and eruptions \citep{mikolajewska2017}. Its inclination is less secure than that of T~CrB, because the two halves of the data give 58 and 84 degrees and the period is close to one year (Section~\ref{sec:methods}). A 1.2\msun{} white dwarf would need an inclination near 58 degrees, a heavier giant or a larger radial-velocity amplitude, so we regard RS~Oph as a constraint rather than a measurement. In CI~Cyg the white dwarf has $0.51^{+0.09}_{-0.07}$\msun{} for a 1.5\msun{} giant (Section~\ref{sec:methods}).

\section{Discussion}
Figure~3 collects the first masses of compact objects in wide accreting binaries measured with a geometric inclination. Three consequences follow.

First, masses from accretion-torque theory should be treated with caution. Torque models link a pulsar's spin evolution to its mass, magnetic moment and magnetospheric coupling \citep{ghosh1979}. When the mass is left free, uncertainty in the coupling, large for wind-fed pulsars, and any error in the distance are absorbed into it. With masses fixed independently, spin histories instead constrain magnetic fields and accretion geometry. Second, in at least three $\gamma$~Cas stars the companion is lighter than neutron stars formed in supernovae, so the hard X-rays are unlikely to come from a neutron star. Third, the ignition mass, accretion rate and type Ia prospects of T~CrB, the best-known recurrent nova, can now be assessed from a measured white-dwarf mass rather than an assumed one.

How light can a neutron star be? Iron-core collapse is expected to leave none lighter than about 1.2\msun{} \citep{suwa2018,muller2025}, and the lightest precisely weighed neutron star, at 1.17\msun{} \citep{martinez2015}, lies at this limit, although its companion has itself been suggested to be a white dwarf \citep{tauris2019}. The neutron star in IGR~J16194$-$2810 lies close to the limit, and the three light companions of $\gamma$~Cas stars below it; were any of them found to be a neutron star, it would require a new formation channel. Geometric masses, which need no model of the X-ray emission, can thus map the lower edge of the neutron-star mass distribution, which records how neutron stars form and is the part least altered by accretion.

These measurements are a beginning. Gaia's fifth data release will double the time baseline and reach fainter systems. The DR4 non-single-star catalogue already contains astrometric orbits for many Be stars and symbiotic binaries \citep{gaiadr4massive}, which spectroscopic orbits would make weighable. Having found dormant black holes and neutron stars in quiet binaries, Gaia now weighs their accreting counterparts, so that the compact objects of wide binaries can be compared across their evolution.

\clearpage
\section{Methods}\label{sec:methods}

\subsection{Gaia DR4 epoch astrometry}
For each system we retrieved the DR4 epoch astrometry of the Gaia mission \citep{gaia2016} from the Gaia archive. It gives, for every CCD transit, the along-scan abscissa, its formal uncertainty, the scan angle, the along-scan parallax factor and the colour factor \citep{gaiadr4,gaiadr4astrom}. We used the astrometric-field CCDs flagged as used in the astrometric solution, which gives 500--1{,}800 measurements in 58--202 field-of-view transits per source (Table~2). The along-scan abscissa was modelled as \citep{gaiadr4astrom}
\begin{equation}
w = s\,\Delta\alpha_* + c\,\Delta\delta + \tau\,(s\,\mu_{\alpha*} + c\,\mu_\delta) + f_w\,\varpi - C_w\,\Delta\nu_{\rm eff} + s\,(BX+GY) + c\,(AX+FY),
\end{equation}
where $s$ and $c$ are the sine and cosine of the scan angle, $\tau$ is the time from the reference epoch, $f_w$ and $C_w$ are the parallax and colour factors, and $A,B,F,G$ are the Thiele--Innes constants of the photocentre orbit, with elliptical coordinates $X,Y$. The position offsets, proper motions, parallax and colour term enter linearly and were marginalized analytically under flat priors. For the detection statistic (below) all linear parameters, including the Thiele--Innes constants, were instead set to their best-fitting values (profile likelihood). For the adopted posteriors we instead sampled the Campbell elements directly, with uniform priors on $a_0$, $\cos i$ and $\Omega$, which is isotropic in orientation, and computed the Thiele--Innes constants from them. The remaining nonlinear parameters are the period, eccentricity, time of periastron and two noise terms. The noise model \citep{moldon2026} adds a term $s_0$ in quadrature to each CCD uncertainty, and a term $s_c$ shared by all CCDs of one transit. The latter absorbs attitude and calibration errors and the photocentre motion of the star itself, which reaches several per cent of the stellar radius in cool giants \citep{decin2026}. Parallaxes were corrected with the DR4 source-specific zero-point, assigned an uncertainty of 0.015\,mas. For stars brighter than $G\approx8$ we also tested a linear (and quadratic) term in the epoch $G$ magnitude, which absorbs a brightness-dependent along-scan offset of saturated or gated images. Where this term improves the fit significantly (X~Per, BZ~Cru, HD~44458, 60~Cyg) it is adopted. Its effect on the masses is shown for X~Per in Figure~6a and Table~5.

\subsection{Orbit models and sampling}
For systems with circular spectroscopic orbits ($\gamma$~Cas stars, T~CrB, RS~Oph, CI~Cyg, IGR~J16194$-$2810 and the Be+sdO controls) we fixed the eccentricity at zero and the period at the spectroscopic or interferometric value. We left the orbital phase free (model~C) so that it can be compared with the ephemeris afterwards; for T~CrB and RS~Oph we also fitted with a Gaussian phase prior (model~CT), which gives the adopted values. For X~Per we fixed the period, eccentricity, longitude of periastron and periastron time at the X-ray timing values \citep{delgado2001,yatabe2018}. For 4U~1954+319 and 4U~1700+24 we fitted the Gaia data jointly with the published radial velocities \citep{hinkle2020,hinkle2019}, sharing the period, eccentricity, periastron time and the argument of periastron of the luminous star, with free systemic velocities, instrument offsets and a velocity scatter term. In 4U~1700+24 the fit includes the 420-day radial-velocity signal \citep{hinkle2019} as a sinusoid and, independently, an astrometric sinusoid at the same period. The posteriors were sampled with the affine-invariant ensemble sampler \texttt{emcee} \citep{foremanmackey2013} with 48 walkers. The first third of each chain was discarded; convergence was checked with the integrated autocorrelation time and, for 4U~1700+24, with a chain several times longer. We quote inclinations folded to 0--90$^\circ$ unless the sense of rotation matters (Figure~2a). All intervals are 68\% unless stated.

\subsection{Detection and false-alarm tests}
The detection statistic is the improvement $2\Delta\ln L$ when a circular orbit at the known period is added to the single-star model, with the noise terms re-optimized in both. Its null distribution was built from the same statistic at trial periods drawn log-uniformly between 20 and 1{,}500\,d (4{,}000\,d for 4U~1954+319): about 4{,}700 for each $\gamma$~Cas star, whose detections are the weakest, 2{,}500 in the blind scans of X~Per and GX~304-1, and 130--400 for the other systems. We excluded trial periods within one frequency-resolution element ($1/1{,}897$\,d$^{-1}$, set by the time span of the data) or within 8\% of the true period, where the true signal leaks into the trial, and those in a 60--66-day band affected by the scanning law. Every system except the control HR~2142 exceeds the largest null value (Table~2, Figure~5). Because the data contain only about 94 independent frequencies between 20 and 1{,}500\,d, neighbouring trial periods are correlated, and these nulls establish false-alarm probabilities of about 1\%; the single-star controls below give the stronger test. The margins over the largest null value are smallest for BZ~Cru (51 against 38) and V750~Ara (37 against 28), whose orbit sizes also agree with the radial-velocity predictions (Figure~8a).

We also calibrated the statistic on single stars. For each system except 4U~1700+24 we selected eight Gaia DR4 sources 3--20 degrees away with matched magnitude and colour, a renormalized unit weight error below 1.4 and no non-single-star solution, and computed the statistic at the system's period and at 300 random periods (Appendix~\ref{note:12}). At the systems' periods these 104 controls give $2\Delta\ln L=0.3$--27, against 37--235 for the systems. Their values have the median expected for Gaussian noise but a heavier tail. Against all 31{,}000 control values, which include four probable unrecognized binaries, every detection has a false-alarm probability below $1.2\times10^{-3}$.

\subsection{Ephemerides and phase conventions}
For circular orbits we define the conjunction as the time when the luminous star is in front of its companion. The time of periastron in the DR4 non-single-star catalogue is counted from J2017.5 (MJD~57936.375). The catalogue orbit of IGR~J16194$-$2810 confirms this convention, matching the published radial velocities \citep{nagarajan2024} to within one day. Phase differences in Figure~2b combine the Gaia posterior with the published ephemeris uncertainty propagated to the Gaia epoch. Where the sense of motion is not fixed by the data, conjunctions are defined modulo half a cycle.

\subsection{Masses}
Let $M_{\rm L}$ be the mass of the luminous star, $M_{\rm c}$ that of the companion and $a_0$ the angular semi-major axis of the photocentre. We use two routes. Route~A uses only astrometry. If the companion is dark,
\begin{equation}
\frac{M_{\rm c}^3}{(M_{\rm L}+M_{\rm c})^2} = \frac{(a_0/\varpi)^3}{P^2},
\end{equation}
with $a_0/\varpi$ in astronomical units, $P$ in years and masses in solar units. This needs no inclination. Route~B uses the radial-velocity mass function with the Gaia inclination,
\begin{equation}
\frac{M_{\rm c}^3\sin^3 i}{(M_{\rm L}+M_{\rm c})^2} = \frac{P K^3 (1-e^2)^{3/2}}{2\pi G},
\end{equation}
and needs no parallax and is immune to dilution of the photocentre (below). For the X-ray pulsars the timing orbit gives the analogous function from the projected semi-major axis of the neutron star, $a_x\sin i$. For the $\gamma$~Cas stars, whose orbits are measured with modest signal-to-noise ratio in both data sets, we combined the two. Each posterior sample of the astrometric fit was weighted by the likelihood of the published radial-velocity semi-amplitude \citep{naze2026}, with its uncertainty increased by a 20\% systematic term to allow for the emission-line contamination of Be-star velocities. Priors on $M_{\rm L}$ are listed in Table~2. For the Be stars of $\gamma$~Cas systems and controls we used a value typical of the spectral type with a 25\% lognormal scatter. For the red giants we used evolutionary tracks or the published models \citep{nagarajan2024,hinkle2020,hinkle2019,kenyon1991}. For T~CrB we used the interferometric radius (below).

\subsection{Photocentre dilution}
If the companion contributes a fraction $\beta$ of the light in the Gaia band, the photocentre orbit is $a_0 = a\,[q/(1+q) - \beta]$, where $a$ is the relative orbit and $q=M_{\rm c}/M_{\rm L}$. Dilution reduces $a_0$ but leaves the shape and orientation of the ellipse, and hence $i$, $\Omega$ and the phase, unchanged. It biases route~A low and does not affect route~B. In the Be+sdO controls the measured orbits imply $\beta_G = 2$--7\% (Figure~9c), consistent with the contribution expected from hot subdwarfs at Gaia wavelengths. In the white-dwarf symbiotics, light from the ionized nebula and the accretion disc dilutes the photocentre (Figure~2c), so we adopt route~B for them. For the $\gamma$~Cas stars the measured orbit sizes cannot exclude a contribution of a few per cent, so the data do not distinguish white-dwarf from stripped-star companions.

\subsection{Injection--recovery tests}
For each system we simulated 100 data sets (60 for 4U~1700+24) on the real DR4 epochs and scan angles from the maximum-posterior model with the fitted noise terms, and refitted each by maximum likelihood from three starting points. The recovered $a_0$ is biased by less than $0.5\sigma$ of the real-data posterior, and its scatter is 0.74--1.02 times the posterior width. Route-A masses are biased by at most 6\%; route-B masses are biased low where noise pushes the inclination towards edge-on, by 10\% for HD~45995 (Table~14). For the two nearly face-on orbits, X~Per and 4U~1700+24, the refitted inclinations scatter 1.55 and 1.44 times more than the posterior widths, so we widen their inclination intervals by these factors (Figure~1, Table~1); their masses do not depend on the inclination.

\subsection{Validation on Be+sdO binaries}
Five Be+sdO binaries with interferometric visual orbits \citep{klement2024} (7~Vul, V2119~Cyg, 28~Cyg, HD~161306 and 60~Cyg) were run through the $\gamma$~Cas pipeline unchanged. The period was fixed and the phase, size, inclination and node were left free. A sixth, HR~2142, is not detected because its per-CCD scatter (0.85\,mas) is much larger than its expected orbit. The inclinations and senses of rotation agree with interferometry (Figure~2a). The nodes agree modulo 180$^\circ$ to within $2\sigma$, the phases agree (Figure~2b), and the sdO masses from route~B with spectral-type Be masses match the dynamical masses (Figure~9).

\subsection{X~Per}
The Be-star mass was derived from MIST evolutionary tracks \citep{choi2016} at the Gaia distance. The effective temperature dominates its uncertainty. The neutron-star mass scales with the assumed Be-star mass as shown in Figure~6b. With the period, eccentricity and periastron time free, Gaia alone gives $P=252.9^{+1.4}_{-1.3}$\,d and $e=0.24\pm0.11$, consistent with timing ($P=251.0$\,d, $e=0.111$). With the X-ray polarimetric rotating-vector model \citep{mushtukov2023,poutanen2020}, the Gaia orbit puts the neutron-star spin 25--32 degrees from the orbital angular momentum, but an isotropic spin would give less than $40^\circ$ in 12\% of cases.

\subsection{GX~304-1}
The published timing orbits \citep{sugizaki2015} depend on how the spin-up torque during outbursts is modelled. We refitted Fermi GBM pulse frequencies with a torque proportional to a power of the Swift/BAT flux. The projected semi-major axis $a_x\sin i$ changes by a factor of 1.7 between plausible torque models (Figure~7a). We therefore report the mass for each of four timing orbits with the Be-star mass $12\pm3$\msun: 1.33, 1.43, 0.99 and 1.07\msun, with 95\% upper limits of 1.76, 2.01, 1.48 and 1.56\msun. The adopted $1.2\pm0.3$\msun{} spans these (Table~6). The Gaia orbit size disfavours the timing solution with the torque exponent free, which would need a Be star of about 26\msun.

\subsection{Symbiotic X-ray binaries}
For IGR~J16194$-$2810 we used the DR4 spectroscopic orbit ($K=27.09\pm0.29$\,km\,s$^{-1}$), which agrees with the published orbit \citep{nagarajan2024}. With the published semi-amplitude the mass changes by less than 0.1\msun. For 4U~1954+319 the joint fit with 28 radial velocities \citep{hinkle2020} gives $K=4.00^{+0.13}_{-0.14}$\,km\,s$^{-1}$, $a_0=249^{+13}_{-12}$\uas{} and a parallax of $0.354\pm0.019$\,mas. Requiring the supergiant to lie within its Roche lobe gives an independent lower limit, $M_{\rm NS}>0.90$\msun{} (95\%). For 4U~1700+24, a symbiotic X-ray binary without detected pulsations \citep{masetti2002}, the companion mass follows mainly from $a_0$, the parallax and the radial-velocity amplitude, with the giant mass as the main systematic (Figure~12e). The astrometric amplitude of the 420-day signal is smaller than the reflex motion that a companion causing the 420-day velocity signal would produce in 98.7\% of the joint posterior (Figure~12d).

\subsection{X-ray eclipses of IGR~J16194$-$2810}
The giant's radius, $52\pm5\,R_\odot$, is the value from its spectral energy distribution and luminosity \citep{nagarajan2024,hinkle2024} scaled to the Gaia distance. With the masses of Table~1 the separation is $185\pm6\,R_\odot$, so the neutron star is eclipsed if the inclination lies within $16^\circ$ of edge-on, which holds for more than 99\% of the Gaia posterior, as predicted from the ellipsoidal light curve \citep{nagarajan2024}; the eclipse lasts $17\pm2$\,d. Conjunction, with the giant in front, falls a quarter period before the giant's maximum radial velocity, at MJD~$57821.6\pm1.0$. The ten detections in the eleven pointed X-ray observations in the HEASARC archive (Swift/XRT \citep{bozzo2023}, Chandra, Suzaku and NuSTAR) lie 21--69\,d from conjunction. The only non-detection, Swift/XRT observation 00036116006 (3$\sigma$ upper limit $3\times10^{-13}$\,erg\,s$^{-1}$\,cm$^{-2}$ in 0.3--10\,keV, at least eight times below every detection \citep{bozzo2023}), lies $7.8\pm1.1$\,d after conjunction, inside the eclipse with a probability of 64\%, against 9\% for a randomly timed observation. The data are therefore consistent with an eclipse but do not prove one. An analysis that assumed no eclipse inferred an inclination of 55--70 degrees \citep{hinkle2024}, which the Gaia orbit excludes.

\subsection{Hipparcos--Gaia proper-motion anomalies}
For 4U~1700+24 (HIP~83714) we predicted, for each posterior sample of the joint fit, the difference between the Gaia EDR3 proper motion and the long-term Hipparcos--Gaia proper motion \citep{brandt2021}. The prediction, $(+2.46\pm0.15,-3.42\pm0.12)$\,mas\,yr$^{-1}$, matches the catalogued $(+2.53\pm0.06,-3.44\pm0.08)$\,mas\,yr$^{-1}$ ($\chi^2=0.2$ for 2 degrees of freedom; single star, $\chi^2\approx5{,}000$), and the Hipparcos proper motion, which shares no data with our fit, also agrees ($\chi^2=2.7$). For the shorter orbits the predicted anomalies are below 0.05\,mas\,yr$^{-1}$ (Appendix~\ref{note:11}).

\subsection{$\gamma$~Cas stars}
Periods and semi-amplitudes are from the published radial-velocity orbits \citep{naze2022,naze2026}. Three further stars with radial-velocity orbits (HD~161103, V782~Cas and V2156~Cyg) were analysed in the same way; the results are given in Appendix~\ref{note:1}. For V558~Lyr the period was refined with the DR4 non-single-star solution. In V810~Cas the Gaia orbit is $2.3\pm0.5$ times larger than predicted from the published semi-amplitude, which would imply a semi-amplitude of 14.7 instead of 6.4\,km\,s$^{-1}$. Both halves of the Gaia data give the large orbit, and simulations with the predicted amplitude never reproduce it (Figure~8d). The discrepancy may point to an underestimated velocity amplitude, a third body or a systematic error, and we do not report a mass. The adopted masses assume a dark companion. A stripped helium star like those of the Be+sdO controls would supply 0.6--1.9\% of the light of these Be stars, shrinking the photocentre orbit by 7--15\% and making the masses too low by a similar fraction (Appendix~\ref{note:5}). The radial-velocity route, which is immune to dilution, is less precise; for HD~44458 it gives $1.10^{+0.27}_{-0.20}$\msun{} (Table~3).

\subsection{T~CrB}
The inclination, $65\pm3$ degrees, is robust to splitting the data in time, to the colour and brightness terms and to allowing an eccentric orbit. An inclination of 55$^\circ$ is disfavoured by $2\Delta\ln L=8$. To constrain the giant we modelled the ellipsoidal variability in the Gaia epoch photometry with a numerical Roche-geometry light-curve model. The RP-band semi-amplitude of the $\cos2\phi$ term, $0.0965\pm0.005$\,mag after a slow trend was divided out, requires the giant to fill or nearly fill its Roche lobe at this inclination, almost independently of the mass ratio (Figure~10b). The posterior on the white-dwarf mass combines the Gaia inclination, the radial-velocity mass function \citep{hinkle2025}, the ellipsoidal amplitude and a radius for the giant. With the interferometric radius \citep{norris2026}, corrected to the volume-equivalent radius with the Roche model and scaled to the Gaia distance ($67.6\pm4.2\,R_\odot$; Appendix~\ref{note:7}), we obtain $M_{\rm WD}=1.23\pm0.10$\msun{} and $M_{\rm RG}=0.82^{+0.15}_{-0.13}$\msun. Without a radius it is $1.38^{+0.26}_{-0.28}$\msun; with a radius from the luminosity and effective temperature, $1.11^{+0.14}_{-0.11}$\msun; and with both radii, $1.19\pm0.09$\msun{} (Figure~10c). The earlier value of 1.37\msun{} at 55$^\circ$ \citep{hinkle2025}, obtained with a 0.69\msun{} giant and a white-dwarf prior capped at 1.38\msun, requires at Gaia's inclination a giant of about 1.0\msun. The K-band diameter \citep{norris2026} gives a radius 3\% larger than the H-band value used here. A synchronized giant of this radius would show $v\sin i\approx14$\,km\,s$^{-1}$, whereas 8.7 and 4.75\,km\,s$^{-1}$ have been measured \citep{hinkle2025,munari2025}; the giant rotates sub-synchronously \citep{munari2025}, so its line broadening does not constrain the inclination. The ellipsoidal amplitude, measured during the 2015--2023 high state, is not corrected for light from the hot component, which would raise it.

\subsection{RS~Oph and CI~Cyg}
For RS~Oph, the inclination ($75^{+7}_{-8}$ degrees) and parallax ($0.509\pm0.023$\,mas) agree with the DR4 catalogue orbit, a separate fit of the same data ($68\pm9$ degrees, $0.490\pm0.019$\,mas). Because the 453.6-day period lies about one frequency-resolution element from one year, the orbit and the parallax are partly correlated; the quoted uncertainties are marginalized over this correlation. The first and second halves of the data give $58^{+32}_{-24}$ and $84^{+6}_{-10}$ degrees, so the inclination is less secure than its formal uncertainty suggests. Route~B with the published semi-amplitude \citep{brandi2009} and a 0.8\msun{} giant gives $0.97^{+0.16}_{-0.13}$\msun. CI~Cyg is eclipsing, so it tests the inclination directly; Gaia gives $86^{+2}_{-4}$ degrees, and the DR4 pipeline solution gives $89\pm5$ degrees. The Gaia conjunction precedes the adopted eclipse epoch \citep{yardimci2026} by $17\pm11$\,d. The Gaia photometric minima fall 60--65\,d after it, shifted by wave-like modulations, so we compare phases only at the $\pm25$-d precision of the eclipse ephemeris.

\subsection{Other systems}
Two further Be/X-ray binaries, A~0535+26 and GRO~J1008$-$57, show signals at their timing periods \citep{finger1996,camero2012,kuhnel2013,coe2007} (false-alarm probabilities of about 0.5\%), too weak to constrain the masses (Appendix~\ref{note:9}). Variants of the other analyses are given in Appendices~\ref{note:2}--\ref{note:8}.

\subsection{Order-of-magnitude estimates}
White-dwarf radii in the main text use the zero-temperature mass--radius relation \citep{nauenberg1972}. The post-shock temperature $kT=\frac{3}{16}\mu m_{\rm H}GM/R$ (with $\mu=0.6$) is 13, 21 and 78\,keV for 0.66, 0.86 and 1.32\msun; it is an upper limit to the emission-weighted temperature, which is lowered by cooling below the shock. The ignition mass $\Delta M_{\rm ign}\propto R^4/M$ at 1.23\msun{} exceeds that at 1.37\msun{} by a factor of about 9--11, depending on the adopted Chandrasekhar mass (1.44--1.46\msun), because the zero-temperature radius vanishes at that limit. The factor is therefore only indicative, but a steep dependence is also found in detailed nova models \citep{yaron2005}.

\subsection*{Data availability}
Gaia DR4 data are available from the ESA Gaia archive. The radial-velocity and timing data used are published in the references cited. The fitted posteriors and the tables of this paper will be made available with the published article.

\subsection*{Code availability}
The fitting and analysis code will be made publicly available on publication.

\subsection*{Acknowledgements}
This work has made use of data from the European Space Agency mission Gaia, processed by the Gaia Data Processing and Analysis Consortium (DPAC). Funding for the DPAC has been provided by national institutions, in particular the institutions participating in the Gaia Multilateral Agreement.
An AI assistant (Claude, Anthropic) was used to help write analysis code, run and document the analysis, and draft text. All results, code and text were checked by the authors, who take full responsibility for them.

\clearpage

\bibliographystyle{plainnat}
\bibliography{refs}

\clearpage
\appendix
\section{Additional figures and tables}\label{app:ed}

\begin{figure}[!htbp]
\centering
\includegraphics[width=\textwidth]{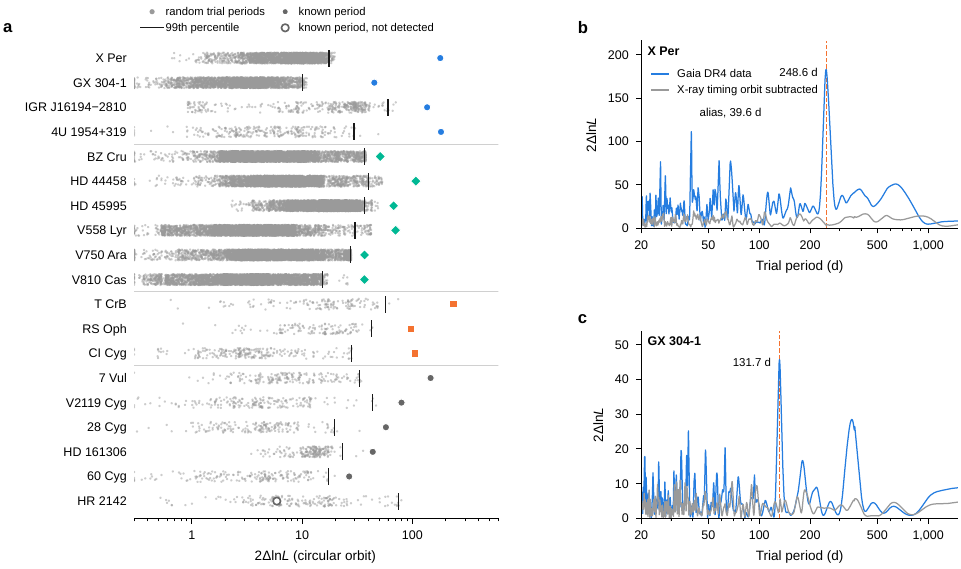}
\caption{\textbf{The reflex orbits are detected at the known orbital periods.}
\textbf{a},~Likelihood improvement, $2\Delta\ln L$, when a circular orbit at the system's known period is added to the single-star astrometric model (coloured symbols), compared with the same statistic at random trial periods (grey points; black tick: 99th percentile). Rows are grouped into neutron-star binaries, $\gamma$~Cas stars, white-dwarf symbiotics and Be+sdO control binaries. Trial periods within one frequency-resolution element or 8\% of the true period, and in the 60--66-day scanning-law band, are excluded. For X~Per and GX~304-1 the grey points come from the blind period scan after subtraction of the X-ray timing orbit. Every known period except that of HR~2142 (open symbol; not detected, per-CCD scatter 0.85\,mas) exceeds all random trials. Values below 0.3 are drawn at 0.3.
\textbf{b},\textbf{c},~Blind circular-orbit period scans of X~Per (\textbf{b}) and GX~304-1 (\textbf{c}). Blue: Gaia DR4 data. Grey: after subtraction of the orbit from X-ray pulse timing. Dashed line: X-ray orbital period. In X~Per the 39.6-day peak is an alias of the 248.6-day orbital peak through the Gaia window function; it vanishes when the timing orbit is removed.}
\end{figure}

\begin{figure}[!htbp]
\centering
\includegraphics[width=\textwidth]{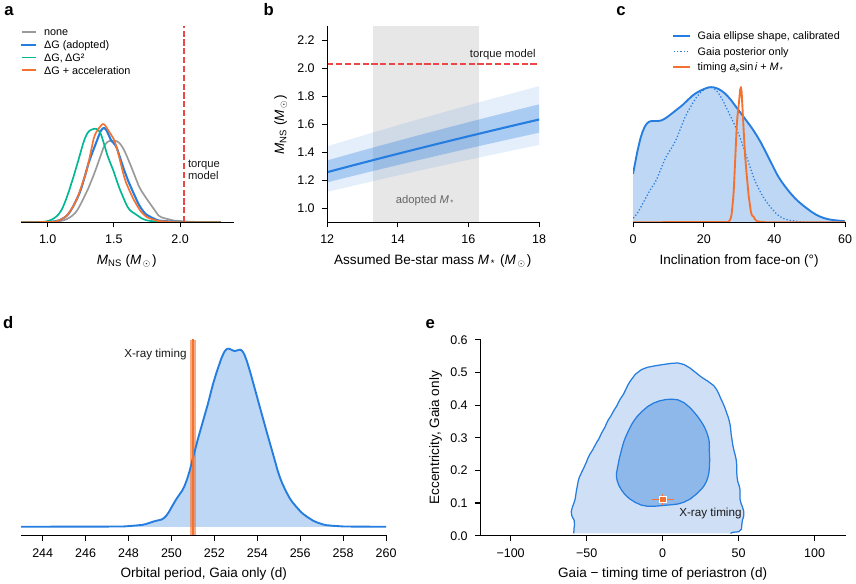}
\caption{\textbf{Robustness of the neutron-star mass in X~Per.}
\textbf{a},~Posterior distributions of the neutron-star mass for four treatments of the brightness-dependent instrumental term: none (1.50\msun), linear in $G$ (adopted, 1.44\msun; 1.43\msun{} in Table~1, the difference being Monte Carlo noise), linear and quadratic (1.35\msun), and linear plus an acceleration term (1.43\msun). The dashed line is the accretion-torque estimate \citep{yatabe2018}.
\textbf{b},~Neutron-star mass against the assumed mass of the Be star (line: median; bands: 68\% and 95\% intervals, statistical only). The grey band marks the adopted Be-star mass, $14.8\pm1.5$\msun. The torque-model mass would need a Be star of about 25\msun.
\textbf{c},~Inclination of the orbit from face-on. Blue (filled): from the shape of the Gaia orbital ellipse, $21^{+13}_{-14}$ degrees (below 42$^\circ$ at 95\% confidence), with the posterior spread (dotted, $\pm9^\circ$) widened by 1.55 to match the scatter of refits to simulated data (Section~\ref{sec:methods}). Orange: from the X-ray timing $a_x\sin i$, the Gaia orbit size and the Be-star mass, $30\pm1$ degrees. Curves are scaled to unit peak.
\textbf{d},~Orbital period from the Gaia data alone, with period, eccentricity and time of periastron free: $252.9^{+1.4}_{-1.3}$\,d. Orange line and band: the X-ray timing period \citep{yatabe2018} and its 1$\sigma$ uncertainty.
\textbf{e},~Gaia-only eccentricity against the difference between the Gaia and X-ray timing times of periastron. Contours enclose 68\% and 95\% of the posterior. The orange square is the timing orbit; its horizontal bar is the timing ephemeris propagated to the Gaia epoch.}
\end{figure}

\begin{figure}[!htbp]
\centering
\includegraphics[width=\textwidth]{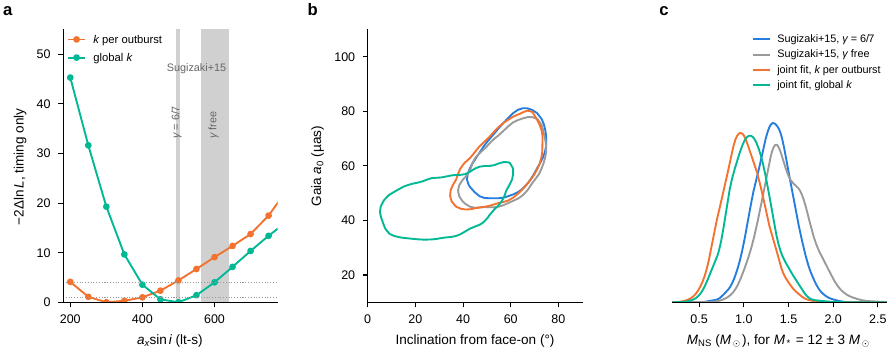}
\caption{\textbf{In GX~304-1 the X-ray timing orbit depends on the torque model, and the neutron-star mass follows it.}
\textbf{a},~Timing-only profile likelihood of the projected semi-major axis of the neutron star, $a_x\sin i$, from Fermi GBM pulse frequencies. The spin-up torque is modelled as proportional to a free power of the Swift/BAT flux, with the torque constant free for each outburst (orange) or common to all outbursts (green). Dotted lines: $-2\Delta\ln L=1$ and 4. Grey bands: the published timing solutions \citep{sugizaki2015}.
\textbf{b},~Gaia photocentre semi-major axis against inclination from face-on for four timing orbits (68\% contours; colours as in \textbf{c}).
\textbf{c},~Neutron-star mass for a Be-star mass of $12\pm3$\msun{} for each timing orbit: published solutions \citep{sugizaki2015}, $1.33\pm0.22$\msun{} and $1.43^{+0.30}_{-0.22}$\msun; refitted solutions, 0.99 and 1.07\msun. The 95\% upper limits are 1.76, 2.01, 1.48 and 1.56\msun.}
\end{figure}

\begin{figure}[!htbp]
\centering
\includegraphics[width=\textwidth]{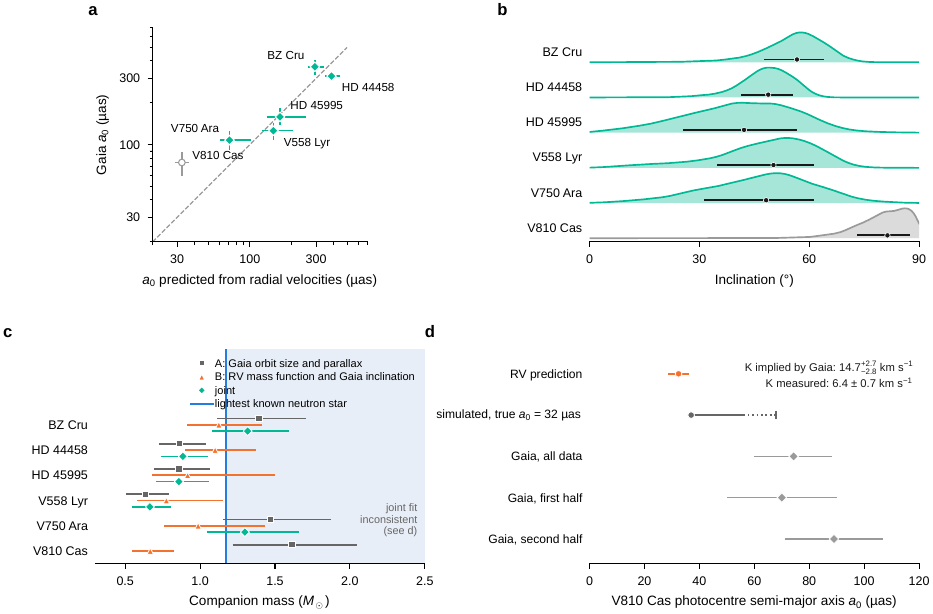}
\caption{\textbf{The companions of $\gamma$~Cas stars.}
\textbf{a},~Gaia photocentre semi-major axis against the value predicted from the published radial-velocity semi-amplitude \citep{naze2026}, the period, Gaia's inclination and Gaia's parallax (dashed line: equality). Five stars agree with the prediction; V810~Cas (open symbol) lies a factor of 2.3 above it.
\textbf{b},~Posterior distributions of the inclination, folded to 0--90$^\circ$ (points and bars: medians and 68\% intervals).
\textbf{c},~Companion mass from the Gaia orbit size and parallax (route~A, grey squares), the radial-velocity mass function with Gaia's inclination (route~B, orange triangles) and the joint astrometric and radial-velocity likelihood (green diamonds), all with a Be-star mass typical of the spectral type. The blue line and shading mark masses above that of the lightest precisely weighed neutron star \citep{martinez2015}. No joint mass is given for V810~Cas.
\textbf{d},~The V810~Cas amplitude test: the $a_0$ expected from the radial-velocity semi-amplitude; the $a_0$ recovered from simulated Gaia data with that amplitude and the fitted noise (point: median; solid line: to the 97.5th percentile; dotted: to the maximum of 150 trials); and the measurement from all data and from each half. Error bars are 68\% intervals.}
\end{figure}

\begin{figure}[!htbp]
\centering
\includegraphics[width=\textwidth]{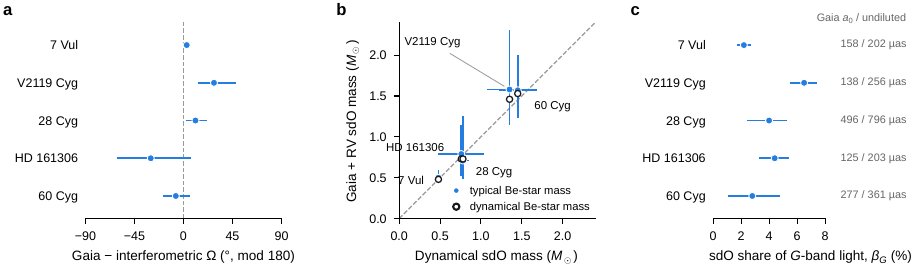}
\caption{\textbf{Be+sdO binaries with interferometric orbits validate the analysis.}
The five systems were fitted with the pipeline used for the $\gamma$~Cas stars, with the period fixed at the interferometric value and the phase, size, inclination and node free.
\textbf{a},~Gaia longitude of the ascending node minus the interferometric value \citep{klement2024}, modulo 180$^\circ$.
\textbf{b},~sdO mass from the Be-star radial-velocity amplitude and the Gaia inclination, against the dynamical mass \citep{klement2024}. Filled: with a Be-star mass typical of the spectral type, as for the $\gamma$~Cas stars. Open: with the dynamical Be-star mass. Dashed line: equality.
\textbf{c},~Fraction of the $G$-band light from the sdO companion, $\beta_G$, implied by the ratio of the Gaia photocentre orbit to the undiluted orbit predicted from the interferometric orbit and mass ratio (ratio listed on the right).
Error bars are 68\% intervals. For 60~Cyg the brightness-dependent instrumental term is included.}
\end{figure}

\begin{figure}[!htbp]
\centering
\includegraphics[width=\textwidth]{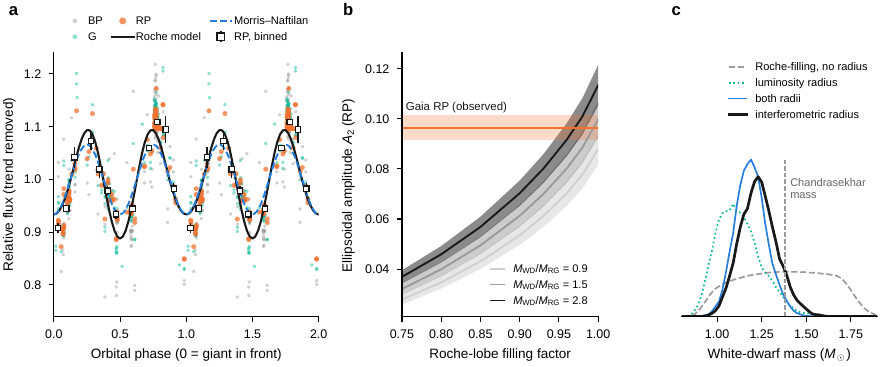}
\caption{\textbf{Ellipsoidal variability and white-dwarf mass of T~CrB.}
\textbf{a},~Gaia DR4 epoch photometry folded on the radial-velocity period and shown over two cycles (phase 0: giant in front of the white dwarf). A slow cubic trend was divided out of each band, removing the brightening of 2015--2023. Points: RP (orange), G (green) and BP (grey); open squares: RP in 16 phase bins ($\pm1$ standard error). Black curve: numerical Roche-model light curve in RP for the solution with the interferometric radius (mass ratio $M_{\rm WD}/M_{\rm RG}=1.49$, Roche-lobe filling factor 0.986, $i=64.5^\circ$). Blue dashed curve: the analytic approximation \citep{morris1993} for the same parameters, which underestimates the amplitude by a factor of 1.39. The excess near phase 0.8 is a small asymmetric term (sin\,$2\phi$ amplitude $-0.018\pm0.004$\,mag in RP) not included in the model.
\textbf{b},~Predicted RP ellipsoidal amplitude against Roche-lobe filling factor at $i=64^\circ$ for three mass ratios (bands: limb-darkening coefficients 0.45--0.75). Orange line and band: the observed amplitude, $0.0965\pm0.005$\,mag, which requires the giant to (nearly) fill its Roche lobe.
\textbf{c},~Posterior distributions of the white-dwarf mass for four treatments of the giant's radius, each combining the Gaia inclination, the radial-velocity mass function and the ellipsoidal amplitude: Roche-filling without radius information (dashed), 1.38 [1.10--1.64]\msun; interferometric radius \citep{norris2026} (thick black, adopted), 1.23 [1.13--1.33]\msun; radius from luminosity and effective temperature (dotted), 1.11 [1.00--1.25]\msun; both radii (blue), 1.19 [1.10--1.28]\msun. Brackets are 68\% intervals; the dashed vertical line is the Chandrasekhar mass.}
\end{figure}

\begin{figure}[!htbp]
\centering
\includegraphics[width=\textwidth]{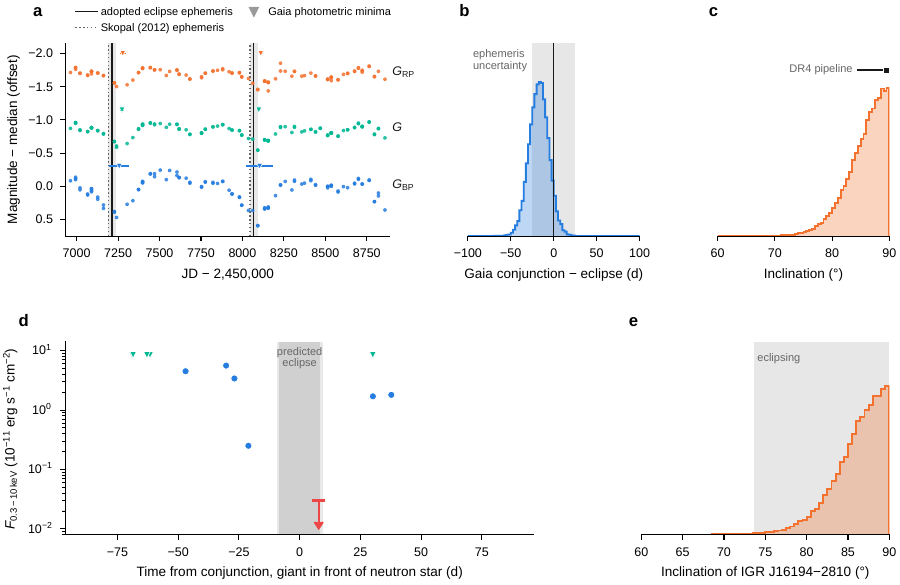}
\caption{\textbf{Edge-on orbits: Gaia recovers the eclipses of CI~Cyg and predicts X-ray eclipses in IGR~J16194$-$2810.}
\textbf{a},~Gaia DR4 BP, G and RP light curves, offset vertically. Solid lines with grey bands: eclipse times from the adopted ephemeris \citep{yardimci2026} ($P=854$\,d; $\pm25$\,d). Dotted lines: the long-term eclipse ephemeris JD\,2441838.8\,+\,852.98\,$E$ \citep{skopal2012}. Triangles with bars: times of minimum fitted to the Gaia photometry in each band ($\pm1\sigma$).
\textbf{b},~Posterior distribution of the Gaia time of conjunction minus the adopted eclipse time, from an orbit fit that used no phase information: $-17\pm11$\,d (grey band: ephemeris uncertainty).
\textbf{c},~Posterior distribution of the Gaia inclination, folded to 0--90$^\circ$: $86^{+2}_{-4}$ degrees, as an eclipsing binary requires. The square with bar is the independent DR4 pipeline solution, $89\pm5$ degrees.
\textbf{d},~X-ray fluxes (0.3--10\,keV) of IGR~J16194$-$2810 against time from conjunction, when the giant is in front of the neutron star, for $P=192.73$\,d and conjunction at MJD~57821.6. Circles: Swift/XRT detections \citep{bozzo2023}. Triangles (placed at the top, flux not to scale): Chandra, Suzaku and NuSTAR detections. Red bar: the only non-detection, a 3$\sigma$ upper limit from Swift/XRT. Dark and light grey bands: median and 84th-percentile half-duration of the eclipse predicted from the Gaia inclination, the giant's radius ($52\pm5\,R_\odot$) and the masses.
\textbf{e},~Posterior distribution of the Gaia inclination of IGR~J16194$-$2810, folded to 0--90$^\circ$. Grey band: inclinations at which the giant eclipses the neutron star. More than 99\% of the posterior lies in the band.}
\end{figure}

\begin{figure}[!htbp]
\centering
\includegraphics[width=\textwidth]{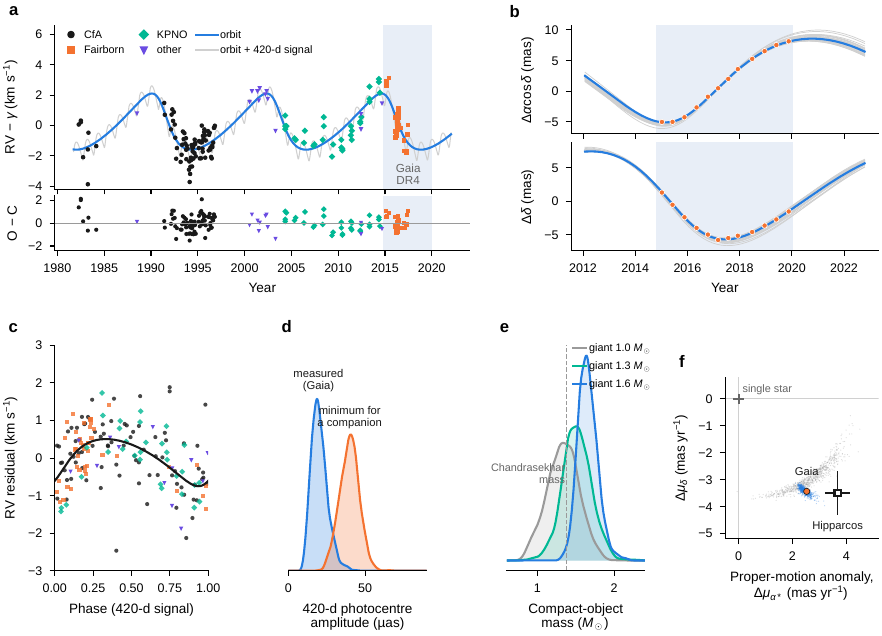}
\caption{\textbf{The joint astrometric and spectroscopic orbit of 4U~1700+24.}
\textbf{a},~Radial velocities of the red giant \citep{hinkle2019} after removal of the systemic velocity and instrumental offsets, with residuals below. Blue: maximum-posterior orbit ($P\approx4{,}480$\,d). Grey: orbit plus the 420-day signal fitted simultaneously. Shaded: span of the Gaia DR4 data.
\textbf{b},~Reflex motion of the giant in right ascension and declination against time. Orange points: Gaia along-scan measurements with position, proper motion, parallax and the 420-day term removed, combined in 12 time bins (error bars smaller than the symbols). Blue: maximum-posterior orbit. Grey: 30 posterior draws.
\textbf{c},~Radial-velocity residuals from the orbit folded on the 420-day period, with the fitted signal (black).
\textbf{d},~Posterior distributions of the photocentre amplitude of the 420-day signal measured by Gaia (blue) and of the minimum amplitude a companion causing the 420-day velocity signal would produce (orange; the reflex $a\sin i$ from the velocity amplitude at Gaia's parallax). Only 1.3\% of the joint posterior has the measured amplitude above this minimum.
\textbf{e},~Posterior distributions of the companion mass from the Gaia orbit size and parallax for three assumed giant masses. The dashed line is the Chandrasekhar mass.
\textbf{f},~Hipparcos--Gaia proper-motion anomalies \citep{brandt2021}: the Gaia EDR3 (orange circle) and Hipparcos (open square) proper motions minus the long-term Hipparcos--Gaia mean motion, with $1\sigma$ bars. Blue and grey points: the anomalies predicted for 800 posterior samples of the joint orbit for the Gaia and Hipparcos observing windows. The cross marks the zero anomaly expected for a single star. The orbit was fitted without these data.}
\end{figure}

\clearpage
\begin{landscape}
\begin{table*}
\centering
\caption{Sample, Gaia DR4 data and detection significance.}\label{tab:ed1}
\scriptsize
\setlength{\tabcolsep}{3pt}
\begin{tabular}{lllllllll}
\toprule
System & Gaia DR4 \texttt{source\_id} & $G$ & $N_{\rm tr}$ ($N_{\rm CCD}$) & Orbit used as prior & $P$ (d) & $K$ (km\,s$^{-1}$) & $M_{\rm lum}$ prior ($M_\odot$) & $2\Delta\ln L$ / null max \\
\midrule
\multicolumn{9}{l}{\textit{Be/X-ray binaries (neutron stars)}} \\
X Per & 168450545792009600 & 6.3 & 86 (756) & X-ray pulse timing \citep{delgado2001,yatabe2018} & $251.0\pm0.2$ & $a_x\sin i=454\pm4$\,lt-s & $14.8\pm1.5$ & 179 / 20 \\
GX 304-1 & 5863533199843070208 & 12.7 & 108 (948) & X-ray pulse timing \citep{sugizaki2015}; joint fits (Section~\ref{sec:methods}) & $132.19\pm0.02$ & $a_x\sin i=357$--$601$\,lt-s & $12\pm3$ & 45 / 11 \\
\addlinespace
\multicolumn{9}{l}{\textit{Symbiotic X-ray binaries (neutron stars)}} \\
IGR J16194$-$2810 & 6039227323926220544 & 11.5 & 68 (598) & RV \citep{nagarajan2024}; Gaia DR4 SB1 & $192.73\pm0.05$ & $27.09\pm0.29$ & $1.0\pm0.2$ & 136 / 71 \\
4U 1954+319 & 2034031438383765760 & 8.4 & 109 (961) & joint Gaia + RV \citep{hinkle2020} (this work) & $1522^{+47}_{-37}$ & $4.00\pm0.13$ & $9^{+6}_{-2}$ & 182 / 49 \\
4U 1700+24 & 4571810378118789760 & 6.8 & 138 (1219) & joint Gaia + RV \citep{hinkle2019} (this work) & $4495^{+61}_{-55}$ & $1.82\pm0.11$ & $1.6^{+0.1}_{-0.2}$ & 650 / -- \\
\addlinespace
\multicolumn{9}{l}{\textit{$\gamma$~Cas stars}} \\
BZ Cru & 6055103928246312960 & 5.2 & 103 (893) & RV \citep{naze2026} & $215.1\pm3$ & $5.1\pm0.4$ & $15\pm25\%$ & 51 / 38 \\
HD 44458 & 3001108264938556800 & 5.6 & 69 (605) & RV \citep{naze2026} & $322.1\pm1.7$ & $5.1\pm0.3$ & $10\pm25\%$ & 108 / 53 \\
HD 45995 & 3328013928239036032 & 6.0 & 83 (728) & RV \citep{naze2026} & $103.1\pm1$ & $6.7\pm0.4$ & $7.3\pm25\%$ & 68 / 48 \\
V558 Lyr & 2051905889641367296 & 6.3 & 88 (770) & RV \citep{naze2026}; DR4 NSS period & $86.88\pm0.24$ & $8.2\pm1.1$ & $5.4\pm25\%$ & 70 / 42 \\
V750 Ara & 5951798797906183936 & 6.6 & 58 (501) & RV \citep{naze2026} & $95.23\pm0.07$ & $6.3\pm0.2$ & $11\pm25\%$ & 37 / 28 \\
V810 Cas & 1996923608103086976 & 8.4 & 101 (888) & RV \citep{naze2026} & $75.8\pm0.7$ & $6.4\pm0.7$ & $11\pm25\%$ & 37 / 26 \\
\addlinespace
\multicolumn{9}{l}{\textit{Symbiotic binaries with white dwarfs}} \\
T CrB & 1220110705972528512 & 8.8 & 202 (1783) & RV \citep{hinkle2025} & $227.5494\pm0.0049$ & $24.086\pm0.06$ & interferometric radius & 235 / 74 \\
RS Oph & 4174878674679897344 & 10.3 & 65 (577) & RV \citep{brandi2009} & $453.6\pm0.4$ & $17.5\pm0.6$ & $0.8\pm25\%$ & 98 / 43 \\
CI Cyg & 2047647756007944576 & 9.2 & 108 (957) & eclipse \citep{yardimci2026}; Gaia DR4 SB1 $K$ & $854\pm2$ & $7.17\pm0.19$ & $1.5\pm25\%$ & 105 / 28 \\
\addlinespace
\multicolumn{9}{l}{\textit{Be+sdO binaries with interferometric orbits (controls)}} \\
7 Vul & 2017735817073815680 & 6.3 & 115 (1010) & interferometric orbit \citep{klement2024} & $69.53$ & $8.7\pm0.2$ & $4.5\pm25\%$ & 146 / 34 \\
V2119 Cyg & 2057982375009189632 & 5.9 & 100 (877) & interferometric orbit \citep{klement2024} & $63.15$ & $12.2\pm2$ & $9\pm25\%$ & 80 / 47 \\
28 Cyg & 2059262344012317312 & 4.9 & 87 (763) & interferometric orbit \citep{klement2024} & $359.3$ & $5.4\pm1.7$ & $7\pm25\%$ & 58 / 33 \\
HD 161306 & 4164870026493734400 & 8.4 & 103 (906) & interferometric orbit \citep{klement2024} & $99.31$ & $5.6\pm0.5$ & $5.5\pm25\%$ & 44 / 36 \\
60 Cyg & 2163533670229171968 & 5.3 & 82 (718) & interferometric orbit \citep{klement2024} & $147.6$ & $11.2\pm1.7$ & $11\pm25\%$ & 27 / 26 \\
HR 2142 & 3018473985947646208 & 5.2 & 66 (584) & interferometric orbit \citep{klement2024} & $80.87$ & $7\pm0.4$ & $11\pm25\%$ & 6 / 79 \\
\bottomrule
\end{tabular}
\par\raggedright\footnotesize Notes. $G$ is the median epoch $G$ magnitude. $N_{\rm tr}$ and $N_{\rm CCD}$ are the field-of-view transits and CCD measurements in the DR4 epoch astrometry. $K$ is the radial-velocity semi-amplitude of the luminous star (for the X-ray pulsars, the timing $a_x\sin i$). $M_{\rm lum}$ is the prior on the luminous-star mass (lognormal for $\pm25\%$). $2\Delta\ln L$: improvement of a circular reflex orbit at the known period over a single-star model; null max: largest value at random trial periods (about 4{,}700 for the $\gamma$~Cas stars, 2{,}500 for X~Per and GX~304-1, 130--400 otherwise), excluding $\pm8\%$ and one frequency-resolution element of the true period (X Per, GX 304-1: blind scan after subtracting the timing orbit; 4U 1700+24: eccentric orbit with radial-velocity elements fixed). HR 2142 is not detected (per-CCD noise 0.85 mas).
\end{table*}
\end{landscape}
\begin{landscape}
\begin{table*}
\centering
\caption{Reflex orbits and compact-object masses ($M_\odot$).}\label{tab:ed2}
\scriptsize
\setlength{\tabcolsep}{3pt}
\begin{tabular}{lllllllll}
\toprule
System & $P$ (d) & $e$ & $a_0$ ($\mu$as) & $i$ ($^\circ$) & $\varpi$ (mas) & $M_{\rm c}$, route A & $M_{\rm c}$, route B & $M_{\rm c}$, adopted \\
\midrule
\multicolumn{9}{l}{\textit{Be/X-ray binaries (neutron stars)}} \\
X Per & $251.0$ & $0.111$ (timing) & $282\pm16$ & $21^{+13}_{-14}$$^{f}$ & $1.612\pm0.024$ & $1.43^{+0.15}_{-0.14}$ & -- & $1.43^{+0.15}_{-0.14}$ \\
GX 304-1 & $132.19$ & $0.46$ (timing) & $46$--$63$ & $34$--$59^{b}$ & $0.57\pm0.02$ & $0.99$--$1.43^{c}$ & -- & $1.2\pm0.3$ \\
\addlinespace
\multicolumn{9}{l}{\textit{Symbiotic X-ray binaries (neutron stars)}} \\
IGR J16194$-$2810 & $192.73$ & $0$ (fixed) & $268^{+18}_{-17}$ & $87^{+2}_{-4}$ & $0.514\pm0.021$ & $1.45^{+0.24}_{-0.22}$ & $1.28\pm0.12$ & $1.28\pm0.12$ \\
4U 1954+319 & $1522^{+47}_{-37}$ & $0.22\pm0.05$ & $249^{+13}_{-12}$ & $67^{+4}_{-4}$ & $0.354\pm0.019$ & $1.33^{+0.33}_{-0.24}$ & $1.11^{+0.24}_{-0.20}$ & $1.33^{+0.33}_{-0.24}$ \\
4U 1700+24 & $4495^{+61}_{-55}$ & $0.275\pm0.011$ & $7150^{+330}_{-250}$ & $16^{+7}_{-9}$$^{f}$ & $1.770^{+0.029}_{-0.027}$ & $1.64^{+0.14}_{-0.12}$ & $0.92^{+1.12}_{-0.28}$ & $1.64^{+0.14}_{-0.12}$$^{d}$ \\
\addlinespace
\multicolumn{9}{l}{\textit{$\gamma$~Cas stars}} \\
BZ Cru & $215.1\pm3$ & $0$ (fixed) & $363^{+43}_{-45}$ & $57^{+7}_{-9}$ & $2.349^{+0.036}_{-0.037}$ & $1.39^{+0.31}_{-0.28}$ & $1.13^{+0.29}_{-0.21}$ & $1.32^{+0.27}_{-0.24}$ \\
HD 44458 & $322.1\pm1.7$ & $0$ (fixed) & $311\pm21$ & $49^{+6}_{-7}$ & $1.918\pm0.028$ & $0.86^{+0.18}_{-0.14}$ & $1.10^{+0.27}_{-0.20}$ & $0.89^{+0.17}_{-0.15}$ \\
HD 45995 & $103.1\pm1$ & $0$ (fixed) & $158^{+25}_{-21}$ & $42^{+14}_{-16}$ & $1.729^{+0.029}_{-0.031}$ & $0.86^{+0.21}_{-0.16}$ & $0.92^{+0.59}_{-0.23}$ & $0.86^{+0.20}_{-0.15}$ \\
V558 Lyr & $86.88\pm0.24$ & $0$ (fixed) & $126\pm17$ & $50^{+11}_{-15}$ & $1.702^{+0.020}_{-0.019}$ & $0.63^{+0.16}_{-0.13}$ & $0.77^{+0.38}_{-0.20}$ & $0.66^{+0.14}_{-0.12}$ \\
V750 Ara & $95.23\pm0.07$ & $0$ (fixed) & $108^{+18}_{-16}$ & $48^{+13}_{-17}$ & $0.962^{+0.024}_{-0.025}$ & $1.47^{+0.41}_{-0.32}$ & $0.99^{+0.45}_{-0.22}$ & $1.30^{+0.36}_{-0.25}$ \\
V810 Cas & $75.8\pm0.7$ & $0$ (fixed) & $74\pm14$ & $81^{+6}_{-8}$ & $0.711^{+0.020}_{-0.021}$ & $1.61^{+0.43}_{-0.40}$ & $0.67^{+0.16}_{-0.12}$ & inconsistent$^{a}$ \\
\addlinespace
\multicolumn{9}{l}{\textit{Symbiotic binaries with white dwarfs}} \\
T CrB & $227.5494\pm0.0049$ & $0$ (fixed) & $454^{+31}_{-30}$ & $65\pm3$ & $1.098^{+0.031}_{-0.032}$ & $0.76^{+0.14}_{-0.12}$ & $1.23^{+0.16}_{-0.13}$ & $1.23\pm0.10^{e}$ \\
RS Oph & $453.6\pm0.4$ & $0$ (fixed) & $185^{+13}_{-14}$ & $75^{+7}_{-8}$ & $0.509\pm0.023$ & $0.34^{+0.07}_{-0.06}$ & $0.97^{+0.16}_{-0.13}$ & $0.97^{+0.16}_{-0.13}$ \\
CI Cyg & $854\pm2$ & $0$ (fixed) & $175^{+13}_{-14}$ & $86^{+2}_{-4}$ & $0.461\pm0.020$ & $0.32^{+0.07}_{-0.05}$ & $0.51^{+0.09}_{-0.07}$ & $0.51^{+0.09}_{-0.07}$ \\
\addlinespace
\multicolumn{9}{l}{\textit{Be+sdO binaries with interferometric orbits (controls)}} \\
7 Vul & $69.53$ & $0$ (fixed) & $158\pm10$ & $85\pm3$ & $3.576\pm0.018$ & $0.39^{+0.08}_{-0.06}$ & $0.49^{+0.09}_{-0.07}$ & $0.477\pm0.020$ (dyn.) \\
V2119 Cyg & $63.15$ & $0$ (fixed) & $138^{+19}_{-17}$ & $46^{+10}_{-13}$ & $2.801^{+0.020}_{-0.021}$ & $0.73^{+0.17}_{-0.14}$ & $1.57^{+0.74}_{-0.41}$ & $1.35\pm0.27$ (dyn.) \\
28 Cyg & $359.3$ & $0$ (fixed) & $498^{+123}_{-98}$ & $64^{+12}_{-11}$ & $3.936^{+0.162}_{-0.166}$ & $0.49^{+0.17}_{-0.14}$ & $0.79^{+0.35}_{-0.27}$ & $0.76\pm0.28$ (dyn.) \\
HD 161306 & $99.31$ & $0$ (fixed) & $124^{+19}_{-18}$ & $36^{+17}_{-15}$ & $2.096^{+0.031}_{-0.029}$ & $0.46^{+0.11}_{-0.10}$ & $0.72^{+0.56}_{-0.23}$ & $0.784\pm0.074$ (dyn.) \\
60 Cyg & $147.6$ & $0$ (fixed; 0.20 true) & $276^{+54}_{-63}$ & $80^{+7}_{-14}$ & $2.522^{+0.047}_{-0.052}$ & $1.05^{+0.31}_{-0.30}$ & $1.57^{+0.44}_{-0.35}$ & $1.45\pm0.23$ (dyn.) \\
\bottomrule
\end{tabular}
\par\raggedright\footnotesize Notes. Medians and 68\% intervals. $\varpi$: parallax from the orbit fit, zero-point corrected. Route A: astrometric mass function $(a_0/\varpi)^3/P^2$ with the luminous-star prior of Table~\ref{tab:ed1} (biased low when the companion contributes light). Route B: radial-velocity mass function with the Gaia inclination. Adopted: joint astrometric + radial-velocity likelihood for the $\gamma$~Cas stars; route B for the white dwarfs; for the Be+sdO controls the dynamical sdO mass \citep{klement2024} is listed for comparison. $i$ is folded to 0--90$^\circ$. $^{a}$Gaia $a_0$ is $2.3\times$ the radial-velocity prediction (Section~\ref{sec:methods}). $^{b}$Range over four timing orbits. $^{c}$Range over the same timing orbits for $M_*=12\pm3$ (Figure~7). $^{d}$For a 1.6\,$M_\odot$ giant; 1.34 (1.0\,$M_\odot$) to 1.52 (1.3\,$M_\odot$). $^{e}$With the interferometric radius and ellipsoidal amplitude (Figure~10). $^{f}$Posterior spread widened by 1.55 (X Per) and 1.44 (4U 1700+24), the scatter of refits to simulated data for these nearly face-on orbits (Section~\ref{sec:methods}).
\end{table*}
\end{landscape}

\clearpage
\section{Supplementary notes}\label{app:si}

\subsection{Systems examined}\label{note:1}
We compiled 103 X-ray binaries, $\gamma$~Cas stars and related binaries with published orbits. For each we predicted the angular semi-major axis of the photocentre orbit, $a_0$, from the orbit, the distance and typical masses for the spectral type, assuming a dark companion. We also computed a signal-to-noise proxy, $a_0/\sigma_{\rm tr}\,(N_{\rm tr}/2)^{1/2}$, where $\sigma_{\rm tr}$ is the typical DR4 per-transit precision at the star's $G$ magnitude and $N_{\rm tr}$ the number of transits. These predictions reproduce the published or measured orbits of X~Per, Cyg~X-1, HD~190467 and MWC~656 to within a factor of about 1.6. Systems whose expected signal was within reach were first analysed with a simplified fit (transits binned, circular orbit at the literature period, a period scan from 15 to 900\,d). Those that showed the orbit were then analysed with the full method of the main article. Table~4 lists the outcome for the Be/X-ray binaries, symbiotic X-ray binaries and $\gamma$~Cas stars.

Most Be/X-ray binaries are too distant for DR4: their expected orbits are below 30\uas{} and the signal-to-noise proxy is below 1. Of those within reach, X~Per and GX~304-1 are weighed, and A~0535+26 and GRO~J1008$-$57 are detected without a useful mass (Appendix~\ref{note:9}). 4U~1145$-$619 and RX~J0440.9+4431 (proxies 7 and 4) are not detected, and RX~J0146.9+6121 shows only a marginal signal. All three symbiotic X-ray binaries within reach are weighed; GX~1+4 is not detected, because its parallax is too small and its distance uncertain.

Fifteen $\gamma$~Cas stars in our list have radial-velocity orbits. Six are detected and weighed in the main article. $\gamma$~Cas and $\zeta$~Tau ($G<3$) and $\pi$~Aqr ($G=4.5$) are brighter than the range in which Gaia astrometry is reliable. HD~162718 has only 21 transits and no DR4 source entry. SAO~49725 and HD~119682 have expected orbits below 30\uas. The remaining three were analysed with the full method of the main article.

\textbf{V2156 Cyg.} Adding a circular orbit at the published radial-velocity period \citep{naze2022}, 126.6\,d, improves the fit by only $2\Delta\ln L=6.2$. An orbit at $150.2\pm0.5$\,d improves it by 119, compared with a largest value of 63 at 304 random periods. An eccentric orbit improves the fit by only a further 2. The period agrees with the orbit in the DR4 catalogue ($151.9\pm0.6$\,d). The neighbouring source at $3.8''$ is 7.4\,mag fainter and cannot produce the signal. The Gaia orbit has $a_0=129^{+12}_{-11}$\uas{} and $i=55^{+6}_{-7}$ degrees. For a Be star of $10.5$\msun{} ($\pm25\%$) the astrometric mass function gives a companion of $1.06^{+0.22}_{-0.19}$\msun, with a 70\% probability of being lighter than 1.17\msun. The published period was derived from sparse emission-line velocities with strong aliases, and a new spectroscopic orbit is needed before the radial velocities can be combined with the astrometry.

\textbf{HD 161103.} The orbit at the radial-velocity period, 224.7\,d, is not detected ($2\Delta\ln L=13.6$; 29\% of random periods give larger values). The fitted orbit is $45\pm15$\uas, $0.36^{+0.17}_{-0.18}$ times the size predicted from the published semi-amplitude \citep{naze2026}, the Gaia parallax and inclination; a ratio of 0.8 or more has a probability of 0.4\%. This ratio does not depend on the mass of the Be star. Either the semi-amplitude, measured from the wings of the H$\alpha$ emission, overestimates the motion of the Be star by a factor of about three, or the period is wrong. A blind period search shows its highest peak at 164.7\,d ($2\Delta\ln L=51$), which is not significant given the number of periods searched. If the period is correct, the astrometry implies a companion lighter than 0.83\msun{} (95\%).

\textbf{V782 Cas.} A source 5.6\,mag fainter lies $1.1''$ from the star and has an unreliable DR4 solution. The star's own per-transit scatter (270\uas) is four times that of stars of similar brightness, and its orbit is measured as $99^{+74}_{-57}$\uas{} at the radial-velocity period. The data constrain neither the orbit nor the companion.

The selection therefore removes no system for which a heavy companion is indicated. In V810~Cas (main article) and HD~161103 the emission-line semi-amplitudes disagree with the astrometry by factors of 2--3, in opposite directions. In the six weighed stars the two agree (Appendix~\ref{note:5}).

\small
\setlength{\tabcolsep}{3pt}
\begin{longtable}{p{3.3cm}p{2.2cm}crcrp{4.6cm}}
\caption{Be/X-ray binaries, symbiotic X-ray binaries and $\gamma$~Cas stars examined.}\label{tab:targets}\\
\toprule
System & Class & $G$ & $P$ (d) & $a_0$ ($\mu$as) & S/N & Outcome \\
\midrule
\endfirsthead
\toprule
System & Class & $G$ & $P$ (d) & $a_0$ ($\mu$as) & S/N & Outcome \\
\midrule
\endhead
\bottomrule
\endfoot
X Per & Be/X-ray & 6.4 & 250 & 310 (211--434) & 25.6 & weighed (main article) \\
RX J0146.9+6121 & Be/X-ray & 11.2 & 330 & 97 (66--135) & 11.3 & marginal (false-alarm fraction 0.04) \\
4U 1145$-$619 & Be/X-ray & 9.0 & 188 & 78 (54--109) & 6.9 & not detected \\
GX 304-1 & Be/X-ray & 12.7 & 132 & 72 (47--108) & 5.9 & weighed (main article) \\
A 0535+26 & Be/X-ray & 8.6 & 111 & 56 (38--78) & 4.4 & detected; mass not constraining (Appendix~\ref{note:9}) \\
RX J0440.9+4431 & Be/X-ray & 10.4 & 150 & 50 (33--72) & 3.8 & not detected \\
GRO J1008$-$57 & Be/X-ray & 13.9 & 249 & 49 (34--66) & 2.4 & detected; mass not constraining (Appendix~\ref{note:9}) \\
XTE J1858+034 & Be/X-ray & 15.3 & 81.0 & 68 (46--97) & 1.9 & not analysed (S/N proxy 1.9) \\
MXB 0656-072 & Be/X-ray & 12.0 & 101 & 21 (15--29) & 1.9 & not detected \\
IGR J06074+2205 & Be/X-ray & 12.2 & 80.0 & 20 (14--27) & 1.6 & not detected \\
SAX J2239.3+6116 & Be/X-ray & 13.9 & 262 & 26 (18--35) & 1.3 & not detected \\
1A 1118$-$615 & Be/X-ray & 11.6 & 24.0 & 11 (8--15) & 1.1 & not detected \\
RX J0812.4$-$3114 & Be/X-ray & 12.5 & 81.3 & 12 (8--17) & 1.1 & not detected \\
Swift J0243.6+6124 & Be/X-ray & 12.4 & 27.6 & 7 (5--10) & 0.7 & not detected \\
SRGA J124404.1$-$632232 & Be/X-ray & 15.2 & 138 & 20 (14--28) & 0.7 & not detected \\
4U 0728$-$25 & Be/X-ray & 11.7 & 34.5 & 5 (3--6) & 0.5 & not detected \\
2S 1417$-$624 & Be/X-ray & 16.2 & 42.2 & 16 (10--22) & 0.4 & not analysed (S/N proxy 0.4) \\
XTE J1946+274 & Be/X-ray & 15.7 & 173 & 15 (10--21) & 0.4 & not analysed (S/N proxy 0.4) \\
GRO J2058+42 & Be/X-ray & 14.1 & 110 & 10 (7--13) & 0.4 & not detected \\
4U 0115+63 & Be/X-ray & 14.4 & 24.3 & 6 (4--8) & 0.3 & not detected \\
V 0332+53 & Be/X-ray & 14.2 & 33.9 & 7 (5--9) & 0.3 & not detected \\
Swift J1626.6$-$5156 & Be/X-ray & 15.7 & 133 & 12 (8--18) & 0.3 & not detected \\
EXO 2030+375 & Be/X-ray & 16.9 & 46.0 & 12 (9--17) & 0.2 & not analysed (S/N proxy 0.2) \\
KS 1947+300 & Be/X-ray & 13.9 & 40.4 & 3 (2--4) & 0.2 & not detected \\
GS 0834-430 & Be/X-ray & 17.9 & 106 & 20 (13--27) & 0.2 & not analysed (S/N proxy 0.2) \\
SAX J2103.5+4545 & Be/X-ray & 13.8 & 12.7 & 4 (3--6) & 0.2 & not analysed (S/N proxy 0.2) \\
4U 1901+03 & Be/X-ray & 18.5 & 22.6 & 14 (9--20) & 0.1 & not analysed (S/N proxy 0.1) \\
IGR J19294+1816 & Be/X-ray & 20.3 & 117 & 40 (27--56) & 0.1 & not analysed (S/N proxy 0.1) \\
MAXI J0655$-$013 & Be/X-ray & 12.4 & -- & -- & -- & not detected \\
GRO J1750$-$27 & Be/X-ray & 20.8 & 29.8 & 3 (2--4) & 0.0 & not analysed (S/N proxy 0.0) \\
SRGA J204318.2+443815 & Be/X-ray & 20.8 & 200 & 22 (15--31) & 0.0 & not analysed (S/N proxy 0.0) \\
2S 1553$-$542 & Be/X-ray & -- & 31.3 & 2 (2--3) & -- & no Gaia counterpart \\
XTE J1543$-$568 & Be/X-ray & -- & 75.6 & 9 (6--12) & -- & no Gaia counterpart \\
2S 1845$-$024 & Be/X-ray & -- & 242 & 19 (13--26) & -- & no Gaia counterpart \\
XTE J1859+083 & Be/X-ray & -- & 38.0 & 7 (5--10) & -- & no Gaia counterpart \\
Cep X-4 & Be/X-ray & 13.9 & -- & -- & -- & no orbit known \\
RX J1037.5$-$5647 & Be/X-ray & 11.3 & -- & -- & -- & no orbit known \\
IGR J01583+6713 & Be/X-ray & 13.7 & -- & -- & -- & no orbit known \\
CXOU J225355.1+624336 & Be/X-ray & 14.6 & -- & -- & -- & no orbit known \\
4U 1700+24 & Symbiotic & 6.8 & 4{,}391 & 5752 (4462--6964) & 182.3 & weighed (main article) \\
4U 1954+319 & Symbiotic & 8.4 & 1{,}532 & 271 (172--424) & 24.0 & weighed (main article) \\
IGR J16194$-$2810 & Symbiotic & 11.5 & 193 & 232 (223--241) & 19.1 & weighed (main article) \\
GX 1+4 & Symbiotic & 15.6 & 1{,}161 & 424 (335--506) & 7.9 & not detected \\
CGCS 5926 & Symbiotic & 13.0 & 151 & 48 (33--68) & 3.3 & not detected \\
Sct X-1 & Symbiotic & 20.6 & -- & -- & -- & no orbit known \\
IGR J17329$-$2731 & Symbiotic & 20.3 & -- & -- & -- & no orbit known \\
3XMM J181923.7$-$170616 & Symbiotic & 20.5 & -- & -- & -- & no orbit known \\
XMMU J174445.5$-$295044 & Symbiotic & -- & -- & -- & -- & no Gaia counterpart \\
IGR J17197$-$3010 & Symbiotic (?) & 20.4 & -- & -- & -- & no orbit known \\
HD 44458 & $\gamma$~Cas & 5.7 & 322 & 361 (257--483) & 23.2 & weighed (main article) \\
BZ Cru & $\gamma$~Cas & 5.2 & 215 & 303 (217--409) & 19.6 & weighed (main article) \\
HD 45995 & $\gamma$~Cas & 6.1 & 103 & 133 (90--183) & 10.7 & weighed (main article) \\
HD 161103 & $\gamma$~Cas & 8.2 & 225 & 135 (99--176) & 10.4 & not detected; orbit at most a third of the radial-velocity prediction (Appendix~\ref{note:1}) \\
V558 Lyr & $\gamma$~Cas & 6.3 & 83.3 & 119 (83--164) & 10.1 & weighed (main article) \\
$\pi$~Aqr & $\gamma$~Cas & 4.5 & 84.1 & 227 (149--325) & 9.0 & too bright; not detected \\
V782 Cas & $\gamma$~Cas & 7.5 & 122 & 75 (52--104) & 8.3 & not constrained: neighbour at $1.1''$ (Appendix~\ref{note:1}) \\
V2156 Cyg & $\gamma$~Cas & 8.7 & 127 & 90 (69--113) & 8.1 & orbit at 150.2 d, not at the radial-velocity period; companion 1.06 (Appendix~\ref{note:1}) \\
$\zeta$~Tau & $\gamma$~Cas & 2.9 & 133 & 783 (579--1004) & 8.1 & too bright for Gaia \\
HD 162718 & $\gamma$~Cas & 8.4 & 267 & 90 (64--117) & 7.3 & 21 transits; no DR4 source entry \\
V750 Ara & $\gamma$~Cas & 6.6 & 95.2 & 72 (53--93) & 6.1 & weighed (main article) \\
V810 Cas & $\gamma$~Cas & 8.4 & 75.8 & 38 (28--48) & 3.5 & detected; size inconsistent with radial velocities (Appendix~\ref{note:5}) \\
$\gamma$~Cas & $\gamma$~Cas & 2.0 & 204 & 533 (343--762) & 3.5 & too bright for Gaia \\
HD 119682 & $\gamma$~Cas & 8.6 & 59.3 & 18 (14--22) & 1.9 & not detected \\
SAO 49725 & $\gamma$~Cas & 9.0 & 137 & 18 (8--29) & 1.6 & catalogue orbit of 1,929 d; unclear \\
HD 45314 & $\gamma$~Cas & 6.7 & -- & -- & -- & no orbit known \\
\end{longtable}
\vspace{-6pt}\par\raggedright\footnotesize Notes. $a_0$: expected photocentre orbit for a dark companion, from the published orbit, the distance and typical masses for the spectral types (range in parentheses). Symbiotic: symbiotic X-ray binary. S/N: expected signal-to-noise proxy for DR4 (Appendix~\ref{note:1}). Not detected: no significant orbit at the literature period in the simplified analysis. Orbits and references for each system are available from the authors.\normalsize

\subsection{X Per}\label{note:2}
X~Per ($G\approx6.3$) faded by 0.6\,mag during DR4. Bright stars are observed with gated CCD readouts, and their along-scan positions can depend on brightness. The residuals show no sky-fixed photocentre shift that correlates with brightness or colour. They do prefer an along-scan offset proportional to the magnitude change, $-220\pm50\,\mu$as\,mag$^{-1}$ ($2\Delta\ln L=20$ for one parameter). This is consistent with an instrumental origin, since the star lies between the reference and saturation magnitudes of the gated calibration. We therefore adopt this term and carry the alternatives through to the mass (Table~5). The orbit size changes by at most 6\%, and the neutron-star mass by up to 0.08\msun. Fits to interleaved halves of the transits give $a_0=299\pm29$ and $290\pm30$\uas. No DR4 source lies within $20''$. With period, eccentricity and periastron time free, the Gaia data alone give $P=252.9^{+1.4}_{-1.3}$\,d, $e=0.24\pm0.11$ and a periastron time within $3\pm20$\,d of the timing ephemeris \citep{delgado2001}.

The astrometric mass function makes the neutron-star mass scale with the Be-star mass, $M_{\rm NS}\propto M_*^{2/3}$ approximately. For $M_*=12$, 15 and 18\msun{} the preferred variant gives $M_{\rm NS}=1.26$, 1.45 and 1.63\msun{} ($\pm0.09$ statistical). The torque-model mass of 2.03\msun{} \citep{yatabe2018} would need $M_*\gtrsim25$\msun, inconsistent with a B0 main-sequence star at 620\,pc. The implied radial-velocity semi-amplitude of the Be star is about 3.8\,km\,s$^{-1}$.

\begin{table}[h]
\centering
\caption{X~Per: instrumental variants of the astrometric model.}
\small
\begin{tabular}{lcccc}
\toprule
Variant & $a_0$ ($\mu$as) & $\varpi$ (mas) & $i$ ($^\circ$) & $M_{\rm NS}$ \\
\midrule
No brightness term & $294\pm19$ & $1.614\pm0.025$ & $26\pm9$ & $1.51\pm0.20$ \\
Linear brightness term (adopted) & $282\pm16$ & $1.612\pm0.024$ & $21\pm9$ & $1.45\pm0.18$ \\
Linear and quadratic brightness terms & $265\pm16$ & $1.603\pm0.023$ & $22\pm9$ & $1.37\pm0.18$ \\
Linear term and acceleration & $281\pm15$ & $1.617\pm0.023$ & $19\pm9$ & $1.44\pm0.18$ \\
\bottomrule
\end{tabular}
\par\raggedright\footnotesize Notes. The orbit is fixed to the X-ray timing period, eccentricity, periastron time and longitude of periastron \citep{delgado2001,yatabe2018}. $\varpi$ is corrected for the DR4 zero-point offset. $i$ is the posterior before the widening by a factor of 1.55 adopted in the main article. $M_{\rm NS}$ is from the astrometric mass function with $M_*=15\pm2.5$\msun; the adopted value in the main article ($1.43^{+0.15}_{-0.14}$\msun) uses $M_*=14.8\pm1.5$\msun{} from evolutionary tracks \citep{choi2016}.
\end{table}

\subsection{GX 304-1 timing orbits}\label{note:3}
The published timing orbits of GX~304-1 \citep{sugizaki2015} were fitted jointly with a model for the spin-up during outbursts, with the torque proportional to a power $\gamma$ of the X-ray flux. The two published solutions ($\gamma=6/7$ fixed, and $\gamma$ free) differ in $a_x\sin i$ by 20\%, and neither fits the data statistically. To test this, we refitted the Fermi GBM pulse frequencies of seven outbursts (50 frequencies) together with the Gaia data. The torque was modelled as $\dot\nu=k F^\gamma$, with $F$ the Swift/BAT daily flux, and either one coefficient $k$ per outburst or one for all. All outbursts occur within about 15\,d of periastron, where the Doppler shift and the accretion spin-up both change monotonically with similar size (1.8 and 1--3\,$\mu$Hz). The two are therefore degenerate, and the timing data alone allow $a_x\sin i$ from about 200 to 600\,lt-s. Table~6 lists the four timing orbits and the neutron-star masses derived from each with the Gaia orbit. Without a prior on the Be-star mass, the joint fits do not constrain the neutron-star mass. A timing orbit free of torque assumptions needs pulse frequencies measured away from periastron.

\begin{table}[h]
\centering
\caption{GX~304-1: neutron-star mass for four timing orbits.}
\small
\setlength{\tabcolsep}{4pt}
\begin{tabular}{lcccccc}
\toprule
Timing orbit & $a_x\sin i$ (lt-s) & $e$ & $\gamma$ & $a_0$ ($\mu$as) & $i$ ($^\circ$) & $M_{\rm NS}$ (95\% upper limit) \\
\midrule
Published, $\gamma=6/7$ & $498\pm6$ & $0.524\pm0.007$ & $6/7$ & $63\pm10$ & $59^{+9}_{-12}$ & $1.33\pm0.22$ (1.76) \\
Published, $\gamma$ free & $601\pm38$ & $0.462\pm0.019$ & free & $59\pm10$ & $58^{+10}_{-14}$ & $1.43^{+0.30}_{-0.22}$ (2.01) \\
Joint, $k$ per outburst & $357^{+92}_{-71}$ & $0.49\pm0.06$ & $0.62^{+0.19}_{-0.13}$ & $59\pm11$ & 56 & $0.99\pm0.23$ (1.48) \\
Joint, one $k$ & $498^{+70}_{-57}$ & $0.47\pm0.04$ & $0.61^{+0.11}_{-0.09}$ & $46\pm9$ & 34 & $1.07\pm0.23$ (1.56) \\
\bottomrule
\end{tabular}
\par\raggedright\footnotesize Notes. Published orbits from \citealt{sugizaki2015}. Joint: GBM pulse frequencies, Swift/BAT-driven torque and Gaia astrometry fitted together. $M_{\rm NS}$ uses $M_*=12\pm3$\msun{} (B0.7--B2 spectral types). The published $\gamma$-free orbit would need $M_*\approx26^{+20}_{-7}$\msun{} without this prior.
\end{table}

\subsection{Symbiotic X-ray binaries}\label{note:4}
\textbf{IGR J16194$-$2810.} The Gaia orbit size agrees with the spectroscopic prediction ($1.09\pm0.08$), and the orbital parallax agrees with the trigonometric one to $1.0\sigma$. The neutron-star mass depends little on the choices made (Table~7). The DR4 and published \citep{nagarajan2024} radial-velocity semi-amplitudes differ by $0.75\pm0.30$\,km\,s$^{-1}$, which shifts the mass by 0.06\msun.

\textbf{4U 1954+319.} The joint fit gives $P=1{,}522^{+47}_{-37}$\,d, $e=0.22\pm0.05$, $K=4.00\pm0.13$\,km\,s$^{-1}$ and $a_0=249\pm13$\uas. Radial-velocity fits alone with the period fixed between 1,300 and 3,500\,d give $K=3.8$--4.8\,km\,s$^{-1}$, so the amplitude is robust. The orbital parallax ($0.420\pm0.034$\,mas) exceeds the trigonometric parallax ($0.354\pm0.019$\,mas) by $1.7\sigma$. Together with IGR~J16194$-$2810 this gives a mean ratio of measured to predicted orbit size of $1.11\pm0.07$ for these two bright, very red stars. This could indicate a colour-dependent parallax offset of about 0.05\,mas, and we regard 10\% as a possible systematic error on their astrometric orbit sizes; it shifts the 4U~1954+319 mass by about 0.13\msun. The mass scales with the assumed supergiant mass (Table~7). Conversely, a 1.4\msun{} neutron star would imply a supergiant of $10.3\pm1.4$\msun.

\textbf{4U 1700+24.} Two independent chains (one 3 times longer) agree to within 0.02\msun{} and $0.2^\circ$. The radial-velocity semi-amplitude and the Gaia orbit size together imply an inclination of $10.3\pm0.7^\circ$, consistent with the astrometric $16^{+7}_{-9}$ degrees. The 420-day radial-velocity signal has a semi-amplitude of $0.61\pm0.10$\,km\,s$^{-1}$. If it were caused by a companion, the giant would move on the sky by at least $39.9$ ($33.3$--$45.7$)\uas{} at any inclination. The measured astrometric amplitude at that period is $19.5$ ($15.1$--$25.2$)\uas, and only 1.3\% of the posterior has a measured amplitude above the minimum. A companion origin of the signal is therefore disfavoured at about $2\sigma$.

\begin{table}[h]
\centering
\caption{Symbiotic X-ray binaries: compact-object mass under different assumptions.}
\small
\begin{tabular}{llc}
\toprule
System & Assumption & $M_{\rm c}$ \\
\midrule
IGR J16194$-$2810 & Route B, DR4 $K$, giant $1.0\pm0.2$\msun{} (adopted) & $1.28\pm0.12$ \\
 & Route B, DR4 $K$, giant $0.99\pm0.03$\msun{} & $1.27\pm0.03$ \\
 & Route B, published $K$ \citep{nagarajan2024}, giant $1.0\pm0.2$\msun{} & $1.22\pm0.12$ \\
 & Route A (no radial velocities), giant $0.99\pm0.03$\msun{} & $1.44^{+0.20}_{-0.17}$ \\
\addlinespace
4U 1954+319 & Route A, supergiant $9^{+6}_{-2}$\msun{} (\citealt{hinkle2020}; adopted) & $1.33^{+0.33}_{-0.24}$ \\
 & Route A, supergiant $9\pm1$\msun{} & $1.29\pm0.14$ \\
 & Route A, supergiant $12\pm2$\msun{} & $1.55\pm0.21$ \\
 & Route B, supergiant $9^{+6}_{-2}$\msun{} & $1.11^{+0.24}_{-0.20}$ \\
 & Route B, supergiant $9\pm1$\msun{} & $1.07\pm0.09$ \\
 & Supergiant within its Roche lobe & $>0.90$ (95\%) \\
\addlinespace
4U 1700+24 & Route A, giant $1.6^{+0.1}_{-0.2}$\msun{} (\citealt{hinkle2019}; adopted) & $1.64^{+0.14}_{-0.12}$ \\
 & Route A, giant $1.3\pm0.3$\msun{} & $1.52\pm0.19$ \\
 & Route A, giant $1.0\pm0.3$\msun{} & $1.34\pm0.19$ \\
 & Route B, giant 1.6\msun{} & $0.92^{+1.12}_{-0.28}$ \\
\bottomrule
\end{tabular}
\par\raggedright\footnotesize Notes. Route A: astrometric mass function; route B: radial-velocity mass function with the Gaia inclination. For 4U~1700+24 route B is weak because the orbit is nearly face-on. For 4U~1954+319 the two routes agree within about $1\sigma$; route A is adopted for consistency with the other neutron-star systems, and the difference may reflect a colour-dependent parallax offset (Appendix~\ref{note:4}).
\end{table}

\subsection{$\gamma$ Cas stars}\label{note:5}
\textbf{Systematic terms.} A brightness term is significant only for HD~44458 ($-509\pm149\,\mu$as\,mag$^{-1}$), where it is adopted. HD~44458 has a physical companion of $G=9.3$ at $4.0''$ with the same parallax, which could affect a few transits. Without the brightness term the orbit size is $296\pm22$ instead of $311\pm21$\uas, and the inclination 52 instead of 49 degrees. Where the radial-velocity ephemeris is precise enough, the Gaia orbital phase agrees with it (HD~44458: $7\pm6$\,d, ephemeris uncertainty 17\,d; BZ~Cru: $-41\pm6$\,d, uncertainty 45\,d; V810~Cas: $-0.2\pm2.4$\,d).

\textbf{Radial-velocity systematic.} The semi-amplitudes \citep{naze2026} are measured from the wings of disc emission lines, which may not follow the Be star exactly. Table~8 compares the joint masses with and without the 20\% systematic error that we add to them, and the semi-amplitude predicted by the astrometry with the measured one. Apart from V810~Cas, the two agree within $1.6\sigma$.

\textbf{Masses without radial velocities.} The astrometric mass function alone, which does not use the semi-amplitudes, gives probabilities of 95\%, 92\% and 99.6\% that the companions of HD~44458, HD~45995 and V558~Lyr are lighter than 1.17\msun{} (for the Be-star masses of Table~2). A luminous companion would make these masses underestimates; for a stripped helium star like those of the Be+sdO controls the expected effect is 7--15\% (below).

\textbf{Dilution test.} A luminous companion would shrink the photocentre orbit relative to the prediction from the radial velocities. Calibrated on the Be+sdO controls, whose companions have absolute magnitudes $M_G=0.8$--3.1 (mean 1.5, scatter 0.9\,mag), an sdO-like companion would supply only 0.6--1.9\% of the light of these luminous Be stars ($M_G=-2.9$ to $-4.1$). The expected ratio of measured to predicted orbit size is then 0.85--0.93, compared with 1 for a dark companion, and the route-A masses would be low by a similar fraction. The observed ratios (Table~8) cannot separate the two: the combined likelihood ratio is 1.5 in favour of dark companions ($\ln B=0.38$). A decisive test would need about 20 stars with ratios measured to 10\%.

\textbf{V810 Cas.} The radial-velocity orbit \citep{naze2022} rests on 13 H$\alpha$ velocities. The Gaia data independently show the 76-day period and the same phase. Injecting the orbit predicted from the radial velocities (32\uas) into simulated data recovered a median of 37\uas{} and never more than 68\uas{} in 150 trials, compared with $74\pm14$\uas{} measured. Halves of the data give $70\pm20$ and $89\pm18$\uas. The excess is therefore not a noise fluctuation. If the astrometry is correct, the true semi-amplitude is $15\pm3$\,km\,s$^{-1}$ and the companion has $1.6\pm0.4$\msun, in the neutron-star range. Photospheric radial velocities over one orbit would decide between the two.

\begin{table}[h]
\centering
\caption{$\gamma$~Cas stars: radial-velocity systematics and the dilution test.}
\small
\setlength{\tabcolsep}{4pt}
\begin{tabular}{lcccccc}
\toprule
Star & $M_{\rm c}$, no systematic & $M_{\rm c}$, 20\% systematic & $K_{\rm pred}$ / $K_{\rm RV}$ (km\,s$^{-1}$) & $r_{\rm obs}$ & $r_{\rm sdO}$ & $\ln B$ \\
\midrule
BZ Cru & $1.26^{+0.24}_{-0.21}$ & $1.32^{+0.27}_{-0.24}$ & $6.3\pm1.3$ / $5.1\pm0.4$ & $1.23\pm0.37$ & $0.88^{+0.07}_{-0.18}$ & $+0.36$ \\
HD 44458 & $0.93^{+0.19}_{-0.16}$ & $0.89^{+0.17}_{-0.15}$ & $4.1\pm0.6$ / $5.1\pm0.3$ & $0.80\pm0.20$ & $0.86^{+0.08}_{-0.20}$ & $-0.26$ \\
HD 45995 & $0.86^{+0.21}_{-0.15}$ & $0.86^{+0.20}_{-0.15}$ & $6.4\pm2.4$ / $6.7\pm0.4$ & $0.94\pm0.41$ & $0.89^{+0.07}_{-0.18}$ & $+0.08$ \\
V558 Lyr & $0.68^{+0.13}_{-0.11}$ & $0.66^{+0.14}_{-0.12}$ & $7.1\pm2.2$ / $8.2\pm1.1$ & $0.85\pm0.34$ & $0.85^{+0.10}_{-0.22}$ & $+0.04$ \\
V750 Ara & $1.26^{+0.34}_{-0.26}$ & $1.30^{+0.36}_{-0.25}$ & $9.3\pm3.0$ / $6.3\pm0.2$ & $1.48\pm0.57$ & $0.93^{+0.04}_{-0.11}$ & $+0.17$ \\
V810 Cas & -- & -- & $14.7\pm2.8$ / $6.4\pm0.7$ & $2.29\pm0.70$ & $0.87^{+0.08}_{-0.19}$ & -- \\
\bottomrule
\end{tabular}
\par\raggedright\footnotesize Notes. $M_{\rm c}$: joint astrometric and radial-velocity mass; the 20\% systematic is adopted in the main article. $K_{\rm pred}$: semi-amplitude predicted from the astrometric orbit; $K_{\rm RV}$: published value \citep{naze2022,naze2026}. $r_{\rm obs}$: measured orbit size divided by the prediction from $K_{\rm RV}$, the Gaia inclination and parallax. $r_{\rm sdO}$: expected ratio for an sdO-like companion. $\ln B$: log likelihood ratio, dark versus sdO-like companion.
\end{table}

\subsection{Be+sdO controls}\label{note:6}
The five controls \citep{klement2024} test the Gaia inclination, node, phase and dilution against interferometric visual orbits (Table~9). The nodes are compared modulo $180^\circ$, because the sign convention differs between orbits solved from the velocities of the sdO star and of the Be star. The light fraction of the sdO, $\beta_G$, follows from the measured photocentre orbit and the interferometric relative orbit and mass ratio. The values derived instead from the radial velocities agree with these, which confirms that the amplitude ratio used in Appendix~\ref{note:5} measures dilution. 60~Cyg has $e=0.20$ but was fitted with a circular orbit, as for the $\gamma$~Cas stars. HR~2142 is not detected, because its per-CCD scatter of 0.85\,mas is much larger than its expected orbit.

\begin{table}[h]
\centering
\caption{Be+sdO controls: Gaia orbits compared with interferometry.}
\small
\begin{tabular}{lccccc}
\toprule
Star & $i$ (not folded), Gaia / interferometry ($^\circ$) & $\Delta\Omega$ mod $180^\circ$ & $a_0$ / undiluted ($\mu$as) & $\beta_G$ (\%) & $M_G$ of sdO \\
\midrule
7 Vul & $95\pm3$ / 98.7 & $3\pm3$ & $158\pm10$ / 202 & $2.2\pm0.5$ & $3.10^{+0.32}_{-0.34}$ \\
V2119 Cyg & $46^{+10}_{-13}$ / 49.5 & $28^{+20}_{-15}$ & $138^{+19}_{-17}$ / 256 & $6.5^{+0.9}_{-1.0}$ & $0.82^{+0.20}_{-0.19}$ \\
28 Cyg & $116^{+11}_{-12}$ / 118.7 & $11^{+11}_{-9}$ & $496^{+121}_{-98}$ / 796 & $4.0^{+1.3}_{-1.6}$ & $0.91^{+0.55}_{-0.37}$ \\
HD 161306 & $36^{+16}_{-15}$ / 34.0 & $-30^{+37}_{-31}$ & $125^{+19}_{-18}$ / 203 & $4.4^{+1.0}_{-1.1}$ & $1.41^{+0.42}_{-0.38}$ \\
60 Cyg & $83^{+14}_{-16}$ / 84.6 & $-7^{+13}_{-12}$ & $277^{+53}_{-61}$ / 361 & $2.8^{+2.0}_{-1.7}$ & $1.12^{+1.16}_{-0.57}$ \\
\bottomrule
\end{tabular}
\par\raggedright\footnotesize Notes. Interferometric inclinations, nodes, relative orbits and mass ratios from \citealt{klement2024}. Inclinations above $90^\circ$ denote clockwise motion. Undiluted: photocentre orbit expected for a dark companion. $\beta_G$: fraction of the $G$-band light from the sdO. The companion masses are in Table~3.
\end{table}

\subsection{T CrB}\label{note:7}
\textbf{Inclination.} The Gaia inclination is unchanged when the data are split in time, when brightness and colour terms are added, when the orbit is allowed to be eccentric, and with or without a prior on the orbital phase (Table~10). The colour term, $51\pm93\,\mu$as\,mag$^{-1}$, is consistent with zero, so the variable light of the hot component does not drive the orbit. The measured orbit is $0.72\pm0.06$ times the prediction from the radial velocities, which implies that about 16\% of the $G$-band light comes from the hot component, as expected in its 2015--2023 active state. Dilution changes the size of the orbit but not its inclination.

\textbf{Giant radius and mass.} The ellipsoidal light curve was modelled with a numerical Roche model with synchronous rotation, gravity darkening ($T\propto g^{0.08}$), linear limb darkening (0.45--0.75) and blackbody spectra at the effective wavelengths of the Gaia bands. The model reproduces the Eggleton Roche-lobe radius to 0.5\% for mass ratios 0.5--2.5. For a Roche-filling giant, the $\cos2\phi$ semi-amplitude in the RP band is 0.088--0.113\,mag for mass ratios $M_{\rm WD}/M_{\rm RG}=0.9$--2.8. It therefore measures the filling factor (the observed $0.0965\pm0.005$\,mag requires a filling factor above 0.97) but not the mass ratio. The predicted ratios of the amplitudes in BP and G to that in RP (1.06 and 1.03) agree with the observed ($1.12\pm0.15$ and $1.11\pm0.11$). The interferometric angular diameter \citep{norris2026}, $0.70\pm0.04$\,mas, corrected to the volume-equivalent diameter with the Roche model (projected-to-volume radius 0.97 at conjunction and 1.025 at quadrature), gives $R=67.6\pm4.2\,R_\odot$ at the Gaia distance. Table~11 lists the masses for the alternative radii.

\textbf{Published masses.} The value $1.37\pm0.01$\msun{} of \citealt{hinkle2025} lies at the upper bound of a prior $M_{\rm WD}<1.38$\msun{} used in that work. Their alternative solution without the parallax constraint ($M_{\rm RG}=0.42$\msun) requires a parallax of 1.329\,mas, which the DR4 value ($1.098\pm0.032$\,mas) excludes at $7\sigma$.

\begin{table}[h]
\centering
\caption{T~CrB and RS~Oph: robustness of the Gaia inclination.}
\small
\begin{tabular}{lcc}
\toprule
Variant & T CrB $i$ ($^\circ$) & RS Oph $i$ ($^\circ$) \\
\midrule
Baseline (profile likelihood) & 64 [62, 66] & 76 [70, 82] \\
First half of the data & 64 [62, 68] & 58 [34, 90] \\
Second half of the data & 62 [56, 66] & 84 [74, 90] \\
Brightness term & 64 [62, 66] & 76 [70, 82] \\
Brightness term with scan-angle dependence & 64 [62, 66] & 80 [74, 86] \\
Eccentric orbit & 64 [62, 66] & 76 [70, 82] \\
Period of the DR4 catalogue orbit (447\,d) & -- & 74 [66, 80] \\
Sampled posterior with phase prior (adopted) & $65\pm3$ & $75^{+7}_{-8}$ \\
\bottomrule
\end{tabular}
\par\raggedright\footnotesize Notes. Brackets: 68\% intervals of the profile likelihood on a $2^\circ$ grid. An inclination of $55^\circ$ is disfavoured by $2\Delta\ln L=8$ (T~CrB) and 7.6 (RS~Oph).
\end{table}

\begin{table}[h]
\centering
\caption{T~CrB: masses for different constraints on the giant radius (first row adopted).}
\small
\begin{tabular}{lcccc}
\toprule
Radius ($R_\odot$) & $M_{\rm RG}$ & $M_{\rm WD}$ (68\%) & $M_{\rm WD}$ (95\%) & $P(M_{\rm WD}>1.35)$ \\
\midrule
Interferometric, $67.6\pm4.2$ & $0.82^{+0.15}_{-0.13}$ & $1.23\pm0.10$ & 1.04--1.45 & 0.13 \\
Both combined, $65.7\pm3.4$ & $0.76^{+0.12}_{-0.11}$ & $1.19\pm0.09$ & 1.03--1.37 & 0.04 \\
Luminosity and temperature, $61.9\pm6.0$ & $0.64^{+0.20}_{-0.13}$ & $1.11^{+0.14}_{-0.11}$ & 0.92--1.40 & 0.05 \\
None (Roche filling only) & $1.04^{+0.49}_{-0.43}$ & $1.38^{+0.26}_{-0.28}$ & -- & 0.54 \\
\bottomrule
\end{tabular}
\par\raggedright\footnotesize Notes. All rows use the Gaia inclination, the radial-velocity mass function \citep{hinkle2025}, the ellipsoidal amplitude and a flat prior on $M_{\rm RG}$. Luminosity radius: 2MASS $K_s$, bolometric correction $2.91\pm0.08$ and $T_{\rm eff}=3560\pm150$\,K at the DR4 distance.
\end{table}

\subsection{RS Oph and CI Cyg}\label{note:8}
In RS~Oph, the giant ($R\approx69\,R_\odot$ from its luminosity and temperature at the Gaia distance) underfills its Roche lobe ($R_L\approx90$--$125\,R_\odot$), so the Roche geometry does not constrain its mass. The white-dwarf mass therefore depends on the giant mass and on the radial-velocity semi-amplitude, which varies between 17 and 20\,km\,s$^{-1}$ across data sets and orbit solutions \citep{brandi2009} (Table~12). The orbital separation, about 1.45\,au, and the giant's radius imply that eclipses require $i\gtrsim80^\circ$, consistent with the Gaia inclination and the absence of deep eclipses. The Gaia distance, $1.96\pm0.09$\,kpc, is smaller than the 2.4--2.7\,kpc often adopted for this system.

In CI~Cyg, the Gaia inclination ($86^{+2}_{-4}$ degrees) agrees with the DR4 catalogue solution ($89\pm5$ degrees). The measured orbit is $0.67\pm0.07$ times the radial-velocity prediction, as expected for a system with a bright hot component and nebula. The minima of the Gaia $G$ and RP light curves (JD~2457273.6 and 2457278.4, $\pm15$\,d) fall about 60\,d after the eclipse epoch adopted in the main article \citep{yardimci2026}, while the astrometric conjunction falls $17\pm11$\,d before it. The optical minima of this system are known to be shifted by wave-like modulations, and the circular fit ignores the small eccentricity ($e=0.17$) of the DR4 spectroscopic orbit. We therefore use the phase only as a coarse check.

\begin{table}[h]
\centering
\caption{RS~Oph and CI~Cyg: white-dwarf mass against the radial-velocity amplitude and giant mass.}
\small
\begin{tabular}{llcccc}
\toprule
System & $K$ (km\,s$^{-1}$) & \multicolumn{4}{c}{$M_{\rm WD}$ for the giant mass given in the header row} \\
\midrule
RS Oph & & $0.75\pm0.15$\msun & $1.0\pm0.2$\msun & & \\
 & 17.1 (combined orbit) & $0.90\pm0.12$ & $1.04\pm0.13$ & & \\
 & 17.5 (adopted) & $0.93\pm0.12$ & $1.07\pm0.14$ & & \\
 & 19.5 (one data set) & $1.11\pm0.14$ & $1.26\pm0.16$ & & \\
\addlinespace
CI Cyg & & 1.0\msun & 1.5\msun{} (adopted) & 2.0\msun & 2.5\msun \\
 & 7.17 (DR4 orbit) & 0.39 & $0.51^{+0.09}_{-0.07}$ & 0.60 & 0.68 \\
\bottomrule
\end{tabular}
\par\raggedright\footnotesize Notes. Route B with the Gaia inclination. RS~Oph semi-amplitudes from \citealt{brandi2009}; a white dwarf of 1.35\msun{} or more needs a giant of at least 1.2--1.6\msun, depending on $K$. CI~Cyg giant mass from \citealt{kenyon1991}.
\end{table}

\subsection{A 0535+26 and GRO J1008$-$57}\label{note:9}
In both Be/X-ray binaries a blind circular period search of the Gaia data peaks close to the timing period (Table~13), and orbits at random periods and phases match or exceed the improvement at the timing orbit in only 0.5\% of trials. With the period, eccentricity and periastron time free, the Gaia data alone give $P=109.1\pm1.6$\,d (A~0535+26, timing 111.07\,d) and $248.0^{+3.9}_{-3.5}$\,d (GRO~J1008$-$57, timing 249.48\,d). At these signal-to-noise ratios (3--4) the fitted orbit sizes are biased high and the inclinations towards edge-on, so fully dynamical masses are unphysical (Be-star masses of 3--5\msun). With a prior on the Be-star mass the neutron-star masses are $1.1\pm0.5$\msun{} (A~0535+26) and 1.1--1.6\msun{} with uncertainties of $\pm0.5$\msun{} (GRO~J1008$-$57). In A~0535+26 the Gaia longitude of periastron agrees with the timing orbit of \citealt{finger1996} ($12\pm22^\circ$). In GRO~J1008$-$57 it differs from the timing orbit \citep{coe2007} by $-62^{+13}_{-11}$ degrees; either the timing eccentricity and longitude of periastron, which date from BATSE, need revision, or noise dominates this weak signal. Both systems will be weighable with the longer baseline of Gaia DR5.

\begin{table}[h]
\centering
\caption{A~0535+26 and GRO~J1008$-$57.}
\small
\begin{tabular}{lcc}
\toprule
 & A 0535+26 & GRO J1008$-$57 \\
\midrule
DR4 source\_id & 3441207615229815040 & 5258414192353423360 \\
$G$ (mag) & 8.63 & 13.90 \\
Transits (CCDs) & 73 (641) & 87 (767) \\
Timing period (d) & $111.07\pm0.07$ \citep{camero2012} & $249.48\pm0.04$ \citep{kuhnel2013} \\
Blind-search peak (d), $2\Delta\ln L$ & 109.2, 13.0 & 247.4, 18.8 \\
False-alarm fraction & 0.005 & 0.005 \\
Gaia-only period (d) & $109.1\pm1.6$ & $248.0^{+3.9}_{-3.5}$ \\
$\Delta\omega$, Gaia $-$ timing ($^\circ$) & $12\pm22$ & $-62^{+13}_{-11}$ \\
Distance (kpc) & $1.77\pm0.08$ & $3.55\pm0.23$ \\
$M_{\rm NS}$ with Be-star prior & $1.07^{+0.52}_{-0.44}$ ($M_*=18\pm4$) & 1.1--1.6, $\pm0.5$ ($M_*=16\pm4$) \\
\bottomrule
\end{tabular}
\par\raggedright\footnotesize Notes. Timing orbit shapes from \citealt{finger1996} for A~0535+26 and \citealt{coe2007} for GRO~J1008$-$57. False-alarm fraction: fraction of random periods and phases with an improvement at least as large as at the timing orbit.
\end{table}

\subsection{Injection--recovery tests}\label{note:10}
Table~14 lists, for each system, the bias and scatter of the refitted orbit size, inclination, orbital phase and masses in simulated data sets generated from the best-fitting model on the real Gaia epochs and scan angles (Section~\ref{sec:methods}). Biases are given in per cent of the true value and, for the orbit size and inclination, in units of the posterior width of the real data. The scatter ratio is the standard deviation of the refits divided by the posterior width. Values near 1 show that the quoted uncertainties are realistic. The masses of route B are biased low where noise scatters the inclination towards edge-on; in a few per cent of simulations of HD~45995, HD~161306 and V2119~Cyg no mass solves the mass function.

\begin{table}[h]
\centering
\caption{Injection--recovery tests: bias and scatter of the refits.}
\footnotesize
\setlength{\tabcolsep}{2.5pt}
\begin{tabular}{lccccccc}
\toprule
System & \multicolumn{2}{c}{$a_0$} & \multicolumn{2}{c}{$i$} & Route A mass & Route B mass & Phase (d) \\
\cmidrule(lr){2-3}\cmidrule(lr){4-5}
 & bias, \% ($\sigma$) & scatter & bias, $^\circ$ ($\sigma$) & scatter & bias (scatter), \% & bias (scatter), \% & bias, scatter \\
\midrule
X Per & +1.4 (+0.24) & 0.95 & +3.6 (+0.40) & 1.55 & +2.0 (6) & -- & +0.1, 0.0 \\
GX 304-1 & +3.2 (+0.20) & 0.99 & +0.6 (+0.06) & 0.82 & +3.2 (17) & -- & $-$0.1, 0.1 \\
IGR J16194$-$2810 & +1.6 (+0.24) & 1.02 & $-$2.5 ($-$0.87) & 0.84 & +2.4 (13) & +0.3 (0) & $-$0.2, 0.4 \\
4U 1954+319 & +0.1 (+0.02) & 0.93 & +0.1 (+0.02) & 0.92 & $-$0.9 (6) & -- & +11.7, 38.2 \\
4U 1700+24 & $-$0.1 & 0.70 & $-$0.7 & 1.44 & +0.7 (4) & -- & period bias $-$9\,d \\
BZ Cru & +0.6 (+0.05) & 0.99 & +0.3 (+0.05) & 0.93 & +1.0 (12) & $-$0.5 (7) & +1.2, 4.1 \\
HD 44458 & +1.6 (+0.23) & 0.87 & $-$0.2 ($-$0.03) & 1.02 & +1.2 (7) & +0.4 (12) & $-$0.2, 6.3 \\
HD 45995 & +1.8 (+0.13) & 1.02 & +5.6 (+0.37) & 0.68 & +2.6 (15) & $-$9.7 (15) & $-$0.4, 5.1 \\
V558 Lyr & +1.9 (+0.15) & 0.78 & +2.4 (+0.18) & 0.58 & +2.9 (11) & $-$3.1 (10) & $-$0.1, 2.9 \\
V750 Ara & +5.4 (+0.36) & 0.87 & +3.5 (+0.24) & 0.68 & +6.3 (16) & $-$5.5 (16) & +0.7, 5.8 \\
V810 Cas & +2.4 (+0.14) & 0.78 & +0.7 (+0.10) & 0.83 & +2.3 (13) & $-$0.1 (2) & $-$0.4, 1.1 \\
\addlinespace
T CrB & +1.2 (+0.19) & 0.82 & +0.6 (+0.17) & 1.00 & +1.8 (8) & $-$0.8 (4) & 0.0, 0.0 \\
RS Oph & +0.2 (+0.02) & 0.95 & +1.3 (+0.18) & 1.10 & +0.7 (10) & $-$1.0 (7) & $-$1.6, 4.3 \\
CI Cyg & +0.5 (+0.07) & 0.89 & $-$3.3 ($-$1.01) & 0.98 & +0.2 (10) & +0.2 (1) & +0.1, 12.0 \\
\addlinespace
7 Vul & 0.0 (+0.01) & 0.95 & +0.2 (+0.06) & 1.08 & $-$0.1 (6) & 0.0 (1) & +0.2, 0.7 \\
V2119 Cyg & +0.7 (+0.06) & 0.90 & +2.0 (+0.17) & 0.60 & +0.7 (11) & $-$2.8 (10) & +0.4, 2.7 \\
28 Cyg & +1.3 (+0.06) & 0.91 & +1.0 (+0.09) & 0.78 & +1.5 (22) & $-$1.0 (9) & +1.6, 6.6 \\
HD 161306 & +6.5 (+0.44) & 0.99 & +8.3 (+0.53) & 0.92 & +6.5 (16) & $-$16.1 (26) & +1.0, 6.6 \\
60 Cyg & +2.8 (+0.14) & 0.74 & $-$1.6 ($-$0.16) & 0.67 & +2.9 (16) & +0.3 (2) & $-$0.2, 4.8 \\
\bottomrule
\end{tabular}
\par\raggedright\footnotesize Notes. 100 simulated data sets per system (60 for 4U~1700+24). Bias: median of the refits minus the true value; in parentheses, in units of the posterior width of the real data. Scatter: standard deviation of the refits divided by the posterior width. Route A and route B: masses from the astrometric and radial-velocity mass functions (for 4U~1700+24, the joint-fit mass for a 1.6\,$M_\odot$ giant). The phase is fixed by the timing orbit for the X-ray pulsars and by a prior from the radial-velocity ephemeris for T~CrB.
\end{table}

\subsection{Hipparcos--Gaia proper-motion anomalies}\label{note:11}
Table~15 compares, for every system with an entry in the Hipparcos--Gaia Catalog of Accelerations \citep{brandt2021}, the catalogued difference between the Gaia EDR3 proper motion and the long-term Hipparcos--Gaia mean motion with the difference predicted from our posterior orbit (Section~\ref{sec:methods}). RS~Oph, IGR~J16194$-$2810, GX~304-1 and 4U~1954+319 have no catalogue entry. Only for 4U~1700+24, whose 12-year orbit is comparable to the 25-year baseline, is a measurable anomaly expected, and it is recovered ($\chi^2=0.2$). For all shorter orbits the predicted anomalies are below 0.05\,mas\,yr$^{-1}$, smaller than the catalogue errors. The significant anomalies of V558~Lyr, CI~Cyg, 7~Vul, V2119~Cyg and 60~Cyg are therefore not caused by the orbits we measure. They have the size expected from a distant bound companion, or from residual systematic errors in the proper motions of bright stars, which the catalogue inflates but may not fully remove. A companion on a period of decades would add a nearly linear drift over the 5.5-year DR4 baseline that is absorbed by the proper motion and would not bias the fitted orbits.

\begin{table}[h]
\centering
\caption{Hipparcos--Gaia proper-motion anomalies observed and predicted from the Gaia DR4 orbits.}
\footnotesize
\begin{tabular}{lccc}
\toprule
System & Observed $(\Delta\mu_{\alpha*},\Delta\mu_\delta)$ & Predicted $(\Delta\mu_{\alpha*},\Delta\mu_\delta)$ & $\chi^2$ (2 d.o.f.) \\
 & (mas\,yr$^{-1}$) & (mas\,yr$^{-1}$) & observed\,$-$\,predicted \\
\midrule
X Per & $(+0.04\pm0.08,\ -0.08\pm0.05)$ & $<0.01$ & 3.3 \\
4U 1700+24 & $(+2.53\pm0.06,\ -3.44\pm0.08)$ & $(+2.46\pm0.15,\ -3.42\pm0.12)$ & 0.2 \\
\addlinespace
BZ Cru & $(-0.02\pm0.10,\ +0.13\pm0.10)$ & $(+0.01,\ -0.01)$ & 2.8 \\
HD 44458 & $(-0.09\pm0.08,\ +0.04\pm0.07)$ & $(+0.01,\ -0.03)$ & 2.1 \\
HD 45995 & $(-0.02\pm0.10,\ +0.00\pm0.08)$ & $(-0.00,\ -0.01)$ & 0.0 \\
V558 Lyr & $(-0.22\pm0.05,\ -0.04\pm0.06)$ & $(-0.01,\ -0.00)$ & 18.2 \\
V750 Ara & $(-0.10\pm0.08,\ +0.06\pm0.06)$ & $(+0.00,\ +0.00)$ & 3.0 \\
V810 Cas & $(-0.04\pm0.03,\ +0.07\pm0.03)$ & $(-0.00,\ +0.00)$ & 5.2 \\
\addlinespace
T CrB & $(-0.05\pm0.04,\ +0.01\pm0.05)$ & $(-0.02,\ +0.02)$ & 0.7 \\
CI Cyg & $(-0.17\pm0.06,\ -0.05\pm0.06)$ & $(+0.00,\ +0.00)$ & 10.5 \\
\addlinespace
7 Vul & $(-0.02\pm0.05,\ -0.21\pm0.06)$ & $(+0.01,\ -0.01)$ & 14.3 \\
V2119 Cyg & $(+0.09\pm0.07,\ +0.23\pm0.08)$ & $(+0.00,\ +0.00)$ & 11.0 \\
28 Cyg & $(-0.16\pm0.14,\ +0.19\pm0.20)$ & $(+0.05,\ -0.08)$ & 3.1 \\
HD 161306 & $(+0.01\pm0.05,\ -0.00\pm0.03)$ & $(-0.00,\ -0.00)$ & 0.1 \\
60 Cyg & $(+0.53\pm0.16,\ -1.09\pm0.20)$ & $(-0.00,\ -0.03)$ & 37.0 \\
\bottomrule
\end{tabular}
\par\raggedright\footnotesize Notes. Observed: Gaia EDR3 minus Hipparcos--Gaia proper motion, with the catalogue correlation used in $\chi^2$. Predicted: posterior median from the adopted orbit; uncertainties of the predictions are below 0.03\,mas\,yr$^{-1}$ except for 4U~1700+24. For 4U~1700+24 the Hipparcos-epoch anomaly, $(+3.68\pm0.47,-3.49\pm0.81)$\,mas\,yr$^{-1}$, also agrees with the prediction, $(+2.63\pm0.71,-2.93\pm0.49)$ ($\chi^2=2.7$); a single-star model gives $\chi^2\approx5{,}000$ for the Gaia anomaly.
\end{table}

\subsection{Noise calibration on single stars}\label{note:12}
For each system except 4U~1700+24 we selected eight control sources from Gaia DR4, 3--20 degrees from the system, within 0.4\,mag in $G$ and 0.3\,mag in $G_{\rm BP}-G_{\rm RP}$, with a renormalized unit weight error below 1.4 and without an entry in any DR4 non-single-star table. For each control we computed the detection statistic used for the systems (Section~\ref{sec:methods}) at the system's orbital period and at 300 random periods drawn log-uniformly between 20 and 1{,}500\,d, with the same exclusions. Table~16 compares the systems with their controls. Four of the 104 controls (Gaia DR4 5864837701762139776, 2941477213879626880, 3344704549108516864 and 2049168552364523520, with $G=5.2$--6.6) have statistics up to 60--124 concentrated at particular periods (45, 70, 120 and 1{,}400--1{,}500\,d), as expected for unrecognized binaries, and produce all control values above 27.3. They cause the larger false-alarm probabilities of BZ~Cru and HD~44458 in the table; against the pooled 31{,}000 values of all controls, every system has a false-alarm probability below $1.2\times10^{-3}$.

\begin{table}[h]
\centering
\caption{Detection statistic of each system compared with eight single stars of matched brightness and colour.}
\footnotesize
\begin{tabular}{lccccccc}
\toprule
System & $2\Delta\ln L$ & Controls at $P$ & Null median & Null max & FAP & $a_0$ & Controls' $a_0$ \\
 & at $P$ & (min--max) & & & & ($\mu$as) & median ($\mu$as) \\
\midrule
X Per & 162 & 0.7--9.7 & 3.6 & 17.8 & $<4.2\times10^{-4}$ & 289 & 24 \\
GX 304-1 & 45 & 0.3--6.6 & 3.5 & 19.0 & $<4.2\times10^{-4}$ & 59 & 11 \\
\addlinespace
IGR J16194$-$2810 & 136 & 1.2--9.1 & 2.5 & 17.2 & $<4.2\times10^{-4}$ & 269 & 31 \\
4U 1954+319 & 182 & 0.5--7.0 & 3.0 & 15.3 & $<4.2\times10^{-4}$ & 249 & 27 \\
\addlinespace
BZ Cru & 51 & 1.8--8.7 & 4.1 & 83.4 & $3.7\times10^{-3}$ & 320 & 48 \\
HD 44458 & 108 & 3.2--27.4 & 4.3 & 124.0 & $1.7\times10^{-3}$ & 300 & 88 \\
HD 45995 & 68 & 1.1--6.0 & 4.0 & 60.9 & $<4.2\times10^{-4}$ & 161 & 29 \\
V558 Lyr & 70 & 1.5--6.9 & 3.8 & 61.8 & $<4.2\times10^{-4}$ & 134 & 29 \\
V750 Ara & 37 & 2.3--9.7 & 4.2 & 26.3 & $<4.2\times10^{-4}$ & 112 & 35 \\
V810 Cas & 37 & 1.0--6.5 & 3.7 & 20.3 & $<4.2\times10^{-4}$ & 82 & 25 \\
\addlinespace
T CrB & 235 & 1.0--8.9 & 3.6 & 20.9 & $<4.2\times10^{-4}$ & 450 & 22 \\
RS Oph & 98 & 1.4--11.1 & 3.5 & 15.6 & $<4.2\times10^{-4}$ & 185 & 16 \\
CI Cyg & 105 & 1.7--9.1 & 2.7 & 23.0 & $<4.2\times10^{-4}$ & 177 & 18 \\
\bottomrule
\end{tabular}
\par\raggedright\footnotesize Notes. Null: the eight controls at the system's period and at 300 random periods each (2{,}408 values). FAP: fraction of null values at or above the system's statistic, $(n+1)/(N+1)$. The statistic here uses the five-parameter single-star model without the additional instrumental terms adopted for X~Per in the main analysis, so its value for X~Per (162) differs from that in Table~2 (179). For a circular orbit with Gaussian noise the statistic follows a $\chi^2$ distribution with four degrees of freedom (median 3.4).
\end{table}

\end{document}